\documentclass{aa}

\usepackage{graphicx}
\usepackage{txfonts}
\usepackage{dcolumn}
\usepackage[colorlinks=true,linkcolor=blue,citecolor=blue,urlcolor=blue]{hyperref}

\AtBeginDocument{\let\linenumbers\nolinenumbers\nolinenumbers}

\newcommand{\teff}{T_{\mathrm{eff}}}
\newcommand{\av}{A_V}
\newcommand{\rv}{R_V}
\newcommand{\ebv}{E(B-V)}
\newcommand{\afive}{A_{550}}
\newcommand{\rfive}{R_{550}}
\newcommand{\efourfive}{E(440-550)}
\newcommand{\logg}{\log g}
\newcommand{\mh}{[\mathrm{M/H}]}

\newcommand{\gaia}{\textit{Gaia}}
\newcommand{\twomass}{2MASS}

\begin{document}

\title{Mapping the Milky Way extinction curve with classical Cepheids}

\author{Huajian Wang\inst{1,2}\email{wanghuajian@bao.ac.cn}
\and Xiaodian Chen\inst{1,2,3}\corrauth{chenxiaodian@nao.cas.cn}
\and Shu Wang\inst{1,2}\email{shuwang@nao.cas.cn}
\and Richard I. Anderson\inst{4}\email{richard.anderson@uni-goettingen.de}}

\institute{CAS Key Laboratory of Optical Astronomy, National Astronomical Observatories, Chinese Academy of Sciences, Beijing 100101, China
\and School of Astronomy and Space Science, University of the Chinese Academy of Sciences, Beijing 100049, China
\and Institute for Frontiers in Astronomy and Astrophysics, Beijing Normal University, Beijing 102206, People's Republic of China
\and Institut für Astrophysik und Geophysik, Georg-August-Universität Göttingen, Friedrich-Hund-Platz 1, 37077 Göttingen, Germany}

\date{}

\abstract
  {Classical Cepheids (hereafter Cepheids) are central to mapping the Milky Way and calibrating the extragalactic distance ladder, but these applications require accurate extinction corrections. Most Cepheid analyses assume a universal extinction curve or fixed extinction coefficients. In reality, extinction curves vary among sight lines, and finite-width passband nonlinear effects make extinction coefficients depend on the stellar spectrum, passband transmission curve, and amount of extinction.}
  {We aim to infer the monochromatic extinction \(\afive\) and total-to-selective extinction ratio \(\rfive\) toward individual Galactic Cepheids and map the spatial variation of \(\rfive\) across the Galactic disk.}
  {We forward model photometric spectral energy distributions in \(G_{\rm BP}\), \(G\), \(G_{\rm RP}\), \(J\), \(H\), \(K_s\), and \(W1\) using MARCS-based BOSZ spectra, the Gordon et al. (2023) extinction law, and the corresponding passband transmission curves. The Bayesian model simultaneously infers \(\teff\), \(\logg\), \(\mh\), \(\afive\), \(\rfive\), and \(\log(R/D)\). Period--color relations calibrated with Large Magellanic Cloud Cepheids alleviate the \(\teff\)--\(\afive\) degeneracy, while period--flux-weighted gravity and Galactic metallicity gradient relations provide additional constraints.}
  {We derive stellar and extinction parameters for 2410 Galactic Cepheids. The inferred \(\afive\) values span approximately \(0\)--\(15\) mag, with a median uncertainty of \(0.120\) mag. The \(\rfive\) uncertainty decreases with increasing \(\afive\), making highly extinguished Cepheids the most precise probes. For the 1847 Cepheids with \(\sigma(\rfive)<0.1\), the approximately Gaussian distribution has \(\rfive=3.012^{+0.247}_{-0.237}\). To our knowledge, this sample provides the first large-scale Cepheid-based map of \(\rfive\) across much of the near side of the Galactic disk. The \(\rfive\) values vary substantially among sight lines but show a coherent trend: more highly extinguished sight lines preferentially have lower
  \(\rfive\), with the smallest values toward the heavily obscured inner Galaxy.}
  {Cepheids provide powerful probes of spatial variations in both extinction and extinction-curve shape across the Galactic disk.}


\maketitle

\section{Introduction}
\label{sec:introduction}
Classical Cepheids (hereafter Cepheids) occupy a distinctive role at the intersection of
stellar astrophysics, Galactic studies, and observational cosmology
\citep{2024AandARv..32....4B}. Their well-defined period--luminosity relations underpin the distance ladder from the Milky Way to nearby galaxies, enabling the calibration of Type Ia supernovae and local determinations of the Hubble constant
\citep[e.g.,][]{2012ApJ...758...24F,Riess2022,2026RAA....26h4003C,2026A&A...708A.166H}. As young, luminous stars with measurable distances, ages, kinematics,
and detailed chemical abundances, Galactic Cepheids map the warp and
spiral structure of the disk in three dimensions
\citep[e.g.,][]{2019NatAs...3..320C,2019Sci...365..478S,2021A&A...654A.138M,
2022AandA...668A..40L,2025A&A...698A.230D,2025ApJ...989..213Z},
constrain its rotation and kinematics
\citep[e.g.,][]{Kawata2019,2019ApJ...870L..10M,Ablimit2020,Semczuk2023,Huang2024,Feng2025},
and probe its present-day chemical abundance patterns
\citep[e.g.,][]{2002A&A...381...32A,2014A&A...566A..37G,2022MNRAS.510.1894K,2023A&A...678A.195D,2023ApJ...954..198M,2026AandA...708A..17N}. Realizing the potential of Cepheids in these diverse applications requires reliable corrections for interstellar extinction and, hence, accurate recovery of their intrinsic luminosities and colors.

Two distinct effects complicate extinction corrections. First, the
wavelength dependence of extinction, described by the extinction curve
\(A_\lambda/\av\), varies between galaxies and among sight lines within
the Milky Way \citep[e.g.,][]{Gordon2003,Schlafly2016,
2023ApJ...946...43W,2023ApJS..264...14Z,2025Sci...387.1209Z}.
These variations are associated with spatial differences in the
properties of interstellar dust. The shape of the extinction curve is
commonly characterized by the total-to-selective extinction ratio
\(\rv\equiv \av/\ebv\)
\citep[e.g.,][]{cardelli1989,fitzpatrick1999,2019ApJ...877..116W};
lower \(\rv\) values generally correspond to steeper extinction curves
and are often associated with dust populations containing smaller
characteristic grain sizes \citep{Draine2003}. Second, even for a fixed
extinction curve, the extinction coefficient of a finite-width passband
is not constant. It depends on the integration of the extinguished
stellar spectrum over the passband transmission curve. As extinction
increases, shorter wavelengths within the passband are preferentially
attenuated, shifting the flux-weighted effective wavelength and thereby
changing the measured extinction coefficient. Consequently, passband
extinction does not increase strictly linearly with the dust column.
This nonlinear effect is generally stronger for broader passbands and
more highly extinguished sources
\citep[e.g.,][]{1956ApJ...123...64B,1957ApJ...125..209B,
Girardi2008,2019ApJ...877..116W,2024arXiv240101116M,2026ApJ..1001..114W}.

These complications are often overlooked in conventional Cepheid analyses, where two common approaches are used to account for extinction. Wesenheit magnitudes are defined to remove the extinction term through a prescribed combination of a magnitude and a color, but this definition relies on adopting a fixed extinction coefficient \citep{Madore1982,2026ApJ...998L...9S}. Alternatively, extinction in individual passbands is commonly corrected using fixed extinction coefficients. Neither approach generally accounts for variations in extinction
curves among sight lines or the nonlinear effects described above.

A more direct way to address these limitations is to forward model the observed spectral energy distributions (SEDs). This approach explicitly accounts for the effects of the stellar spectrum, extinction, and extinction-curve shape on the observed photometry, naturally capturing the nonlinear behavior introduced by finite-width passband integration. Cepheid SEDs have previously been modeled in phase-resolved frameworks
that combine multi-band photometry with complementary constraints from
radial velocities, spectroscopic temperatures, and interferometric
angular diameters
\citep[e.g.,][]{2012ApJ...748..107P,2015AandA...584A..80M,
2020A&A...633A..47H,2021AandA...651A.113G,
2021AandA...656A.102T}.
Phase-averaged SED modeling has also been applied to larger samples
to characterize stellar properties and investigate circumstellar
infrared excesses
\citep[e.g.,][]{2020AandA...635A..33G,2025AandA...699A.102G,
2023AandA...676A.136G}. In these studies, however, extinction is either adopted from the literature or inferred using an assumed extinction curve, commonly with a fixed \(\rv=3.1\). Although SED modeling provides a natural framework for treating
passband extinction, it has therefore not yet been used to
systematically investigate variations in the Galactic extinction curve
among sight lines with a large Cepheid sample. To directly characterize extinction-curve variations within the SED
framework, we parameterize extinction using the monochromatic
quantities \(\afive\) and
\(\rfive\equiv\afive/(A_{440}-\afive)\), and infer them jointly with
the stellar parameters. Because \(\afive\) and \(\rfive\) are defined
at fixed wavelengths, they are independent of the stellar spectrum and
passband transmission curve.

Despite these advantages, forward modeling alone does not uniquely separate the intrinsic stellar SED from interstellar extinction. A fundamental challenge is the strong degeneracy between the stellar effective temperature \(\teff\) and extinction \(\afive\), because a hotter, more extinguished star can resemble a cooler, less extinguished one \citep[e.g.,][]{2002AJ....123..915R,2004PASP..116..859M,BailerJones2011}. For field stars, this degeneracy is commonly mitigated by external constraints on one or both quantities. Spectroscopic atmospheric parameters can directly constrain \(\teff\), while three-dimensional dust maps or line-of-sight dust priors constrain the allowed extinction. Parallaxes provide an additional constraint on the absolute luminosity scale; when combined with stellar-evolution models and Galactic stellar-population priors, they limit the range of temperatures, radii, and evolutionary states consistent with the observed SED \citep[e.g.,][]{2012MNRAS.426.2463L,2018MNRAS.476.2556Q,2019AandA...628A..94A,2022MNRAS.513.2719V,2023AandA...674A..27A,2025arXiv250302227S}. These external constraints are less effective for distant, highly extinguished Cepheids. For such sources, high-resolution spectroscopy is incomplete, dust-map estimates may lack sufficient precision or spatial resolution, and Gaia parallaxes become increasingly uncertain beyond several kiloparsecs and remain subject to residual systematic errors \citep{2021A&A...649A...4L}. The intrinsic SED must therefore be constrained using information specific to Cepheids.

Such information is naturally encoded in the pulsation properties of
Cepheids themselves. Cepheids occupy a well-defined instability strip in the Hertzsprung--Russell diagram \citep[e.g.,][]{2016AandA...591A...8A,2020ApJS..247...30D,2024MNRAS.530.5099D,2024AandA...682A.185E,2026ApJS..284...60S} and follow a period--color (PC) relation \citep[e.g.,][]{2003AandA...404..423T,2004MNRAS.350..962K,2014MNRAS.445.2655B,2020MNRAS.493...29D,2025MNRAS.541.2594K}. Their precisely measured periods therefore constrain their intrinsic colors, which in turn provide priors on \(\teff\) \citep{2021AandA...653A..90M}. Because optical-to-infrared SEDs are much more sensitive to \(\teff\) than to surface gravity \(\logg\) or metallicity \(\mh\), the latter two parameters are poorly constrained without high-resolution spectroscopy, which is available for only a subset of Galactic Cepheids. We therefore use the period--flux-weighted gravity relation as a prior on \(\logg\) 
\citep{2020AandA...640A.113G}, and the Galactic radial metallicity gradient as a prior on \(\mh\) \citep{2024AandA...690A.246T}. Their high luminosities allow Cepheids to probe distant and highly
obscured sight lines, while the Cepheid-specific constraints further
improve the robustness of the inferred extinction
parameters. Together, these advantages make Cepheids valuable probes
of extinction-curve variations in regions that are difficult to study
with ordinary field stars.

We develop a Bayesian forward model for the optical-to-infrared SEDs of 2410 Galactic Cepheids. The model combines stellar-atmosphere spectra, variable extinction curves, and Cepheid-specific empirical priors to infer the stellar parameters, the logarithmic angular radius \(\log(R/D)\), \(\afive\), and \(\rfive\) jointly.
After validating the results against independent measurements, we characterize the distribution and spatial variation of \(\rfive\) across the Galactic disk. The remainder of this paper is organized as follows. Sect.~\ref{sec:data-method} describes the data and methodology. Sect.~\ref{sec:results} presents the inferred parameters, their external validation, and the spatial variation of \(\rfive\). Sect.~\ref{sec:discussion} discusses the results and systematic uncertainties, and Sect.~\ref{sec:conclusions} summarizes our conclusions.

\section{Data and methods}
\label{sec:data-method}
\subsection{Calibration of LMC period--color relations}
\label{subsec:lmc_pc}

We calibrate PC relations using Cepheids in the Large Magellanic Cloud (LMC) to constrain the intrinsic colors of Galactic Cepheids. For Galactic Cepheids, the intrinsic colors must be derived after correcting for often substantial extinction, and these corrections depend on the assumed extinction curve. Because spatial variations in the extinction curve are themselves a primary focus of this work, calibrating the PC relations directly from Galactic Cepheids could introduce a circular dependence. The LMC therefore provides a more suitable calibration sample, owing to its large and homogeneous Cepheid population, well-characterized mean optical and infrared photometry, and comparatively modest extinction, which reduces the sensitivity of the inferred intrinsic colors to the adopted extinction correction.

The parent sample contains 4685 Cepheids from the Optical Gravitational Lensing Experiment (OGLE) LMC
Cepheid catalog \citep{2015AcA....65..297S,2017AcA....67..103S,2019AcA....69...87S}. We select the 4329
sources with intensity-mean \(G_{\rm BP}\) and \(G_{\rm RP}\)
photometry in the Gaia Data Release 3 (DR3) \texttt{vari\_cepheid} catalog
\citep{2023gaia_ceph}. We include fundamental-mode (F),
first-overtone (1O), and multimode (F1O and 1O2O) Cepheids. For the PC calibration, we group F and F1O Cepheids into the F family and 1O and 1O2O Cepheids into the 1O family, adopting the fundamental- and first-overtone periods for F1O and 1O2O Cepheids, respectively. Other multimode classifications are excluded.

Where available, we supplement the Gaia photometry with near-infrared
mean magnitudes. The \(J\)- and \(K_s\)-band measurements are taken from
\citet{2022MNRAS.512..563R} and transformed to the Two Micron All Sky Survey (2MASS) photometric
system following \citet{2018MNRAS.474.5459G}, while the \(H\)-band
measurements are adopted from the compilation of
\citet{2016ApJ...832..176I}. In total, \(J\)-, \(H\)-, and \(K_s\)-band
photometry is available for 4050, 3681, and 4041 LMC Cepheids, respectively.

We correct the LMC photometry for extinction using the \(E(V-I)\)
reddening map of \citet{2021ApJS..252...23S} together with the
extinction law of \citet{2023ApJ...946...43W}, adopting \(\rv=3.4\). For the Cepheids used in the calibration, the 16th, 50th, and 84th
percentiles of the map-based \(E(V-I)\) values are 0.075, 0.104, and
0.161 mag, respectively.
For each family, we derive linear relations for the four intrinsic
colors \((G_{\rm BP}-G_{\rm RP})_0\), \((G_{\rm RP}-J)_0\),
\((G_{\rm RP}-H)_0\), and \((G_{\rm RP}-K_s)_0\), of the form
\begin{equation}
C_0 = a\left(\log_{10}P-\log_{10}P_0\right)+b ,
\label{eq:lmc_pc}
\end{equation}
where \(C_0\) is the intrinsic color, \(P\) is the adopted pulsation
period, and \(a\) and \(b\) are the slope and intercept, respectively.
We adopt \(\log_{10}P_0=0.60\) for the F family and
\(\log_{10}P_0=0.25\) for the 1O family, where \(P_0\) is the pivot
period and \(b\) is the intrinsic color at \(P=P_0\). This centering
reduces the slope--intercept correlation.
Each relation is derived independently, with the slope, intercept, and
residual standard deviation recomputed after each iteration of
\(3\sigma\) clipping until the retained sample is unchanged. 

\begin{figure*}[t]
\centering
\includegraphics[width=\textwidth]{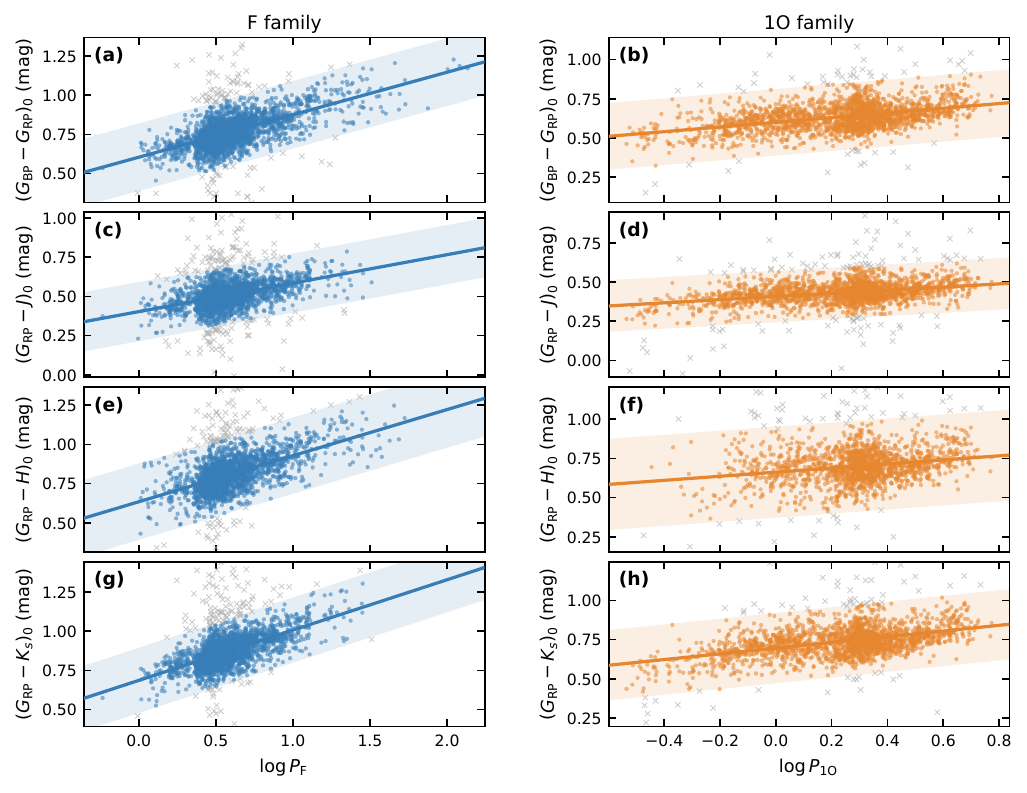}
\caption{LMC PC relations used to construct the intrinsic-color prior. The left and right columns show the F (F+F1O) and 1O (1O+1O2O) families, respectively.  From top to bottom, the fitted colors are \((G_{\rm BP}-G_{\rm RP})_0\), \((G_{\rm RP}-J)_0\), \((G_{\rm RP}-H)_0\), and \((G_{\rm RP}-K_s)_0\).  Blue and orange points show retained inliers after iterative \(3\sigma\) clipping, gray crosses mark sources rejected by the iterative \(3\sigma\)
clipping, solid lines show the best-fitting linear relations, and shaded regions indicate \(\pm3\sigma\).  A common vertical span is used in all panels so that the visual width of each dispersion band is proportional to its fitted scatter.}
\label{fig:lmc_pc_relations}
\end{figure*}

\begin{figure*}[t]
\centering
\includegraphics[width=\textwidth]{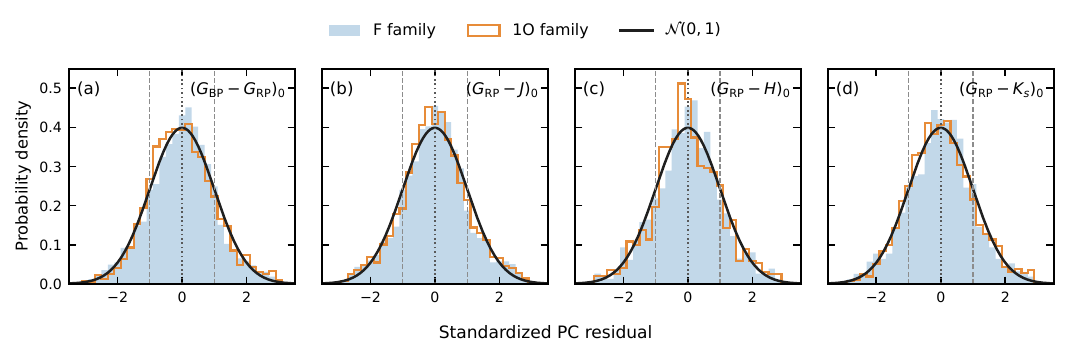}
\caption{Standardized residual distributions of the eight LMC PC relations. Blue and orange outlines show the F (F+F1O) and 1O (1O+1O2O) families, respectively, and the black curve shows the standard-normal probability density.}
\label{fig:lmc_pc_gaussian}
\end{figure*}

Table~\ref{tab:lmc_pc} lists the resulting slopes and intercepts,
their formal uncertainties, the number of Cepheids retained in each
relation, and the standard deviation of the retained residuals. These standard deviations
range from 0.063 to 0.081 mag and from 0.055 to 0.097 mag for the F
and 1O families, respectively. Figure~\ref{fig:lmc_pc_relations}
shows the fitted relations and retained samples. The standardized
residual distributions in Fig.~\ref{fig:lmc_pc_gaussian} are broadly
consistent with a Gaussian distribution. These relations and their residual covariance matrices define
the multivariate intrinsic-color prior used in Sect.~\ref{subsec:sed_fitting} to reduce the
\(\teff\)--\(\afive\) degeneracy.

\begin{table}[t]
\centering
\caption{LMC PC relations\label{tab:lmc_pc}}
\scriptsize
\setlength{\tabcolsep}{2pt}
\resizebox{\hsize}{!}{%
\begin{tabular}{llccrr}
\hline\hline
Mode & Color & \(a\) & \(b\) & \(N_{\rm used}\) & \(\sigma\) \\
\hline
F  & \((G_{\rm BP}-G_{\rm RP})_0\) & \(0.271\pm0.006\) & \(0.767\pm0.001\) & 2310 & 0.072 \\
F  & \((G_{\rm RP}-J)_0\)           & \(0.182\pm0.007\) & \(0.512\pm0.001\) & 2077 & 0.063 \\
F  & \((G_{\rm RP}-H)_0\)           & \(0.294\pm0.008\) & \(0.811\pm0.002\) & 2011 & 0.081 \\
F  & \((G_{\rm RP}-K_s)_0\)         & \(0.321\pm0.007\) & \(0.879\pm0.002\) & 2087 & 0.069 \\
1O & \((G_{\rm BP}-G_{\rm RP})_0\) & \(0.150\pm0.007\) & \(0.638\pm0.002\) & 1854 & 0.071 \\
1O & \((G_{\rm RP}-J)_0\)           & \(0.101\pm0.005\) & \(0.434\pm0.001\) & 1730 & 0.055 \\
1O & \((G_{\rm RP}-H)_0\)           & \(0.130\pm0.013\) & \(0.695\pm0.003\) & 1469 & 0.097 \\
1O & \((G_{\rm RP}-K_s)_0\)         & \(0.182\pm0.007\) & \(0.741\pm0.002\) & 1755 & 0.075 \\
\hline
\end{tabular}
}
\medskip
\parbox{\hsize}{\footnotesize\textit{Notes.} The relations have the form \(C_0=a\left(\log_{10}P-\log_{10}P_0\right)+b\), with \(\log_{10}P_0=0.60\) for the F family and \(\log_{10}P_0=0.25\) for the 1O family. Here \(P_0\) is the pivot period and \(b\) is the intrinsic color at \(P=P_0\). The quoted uncertainties on \(a\) and \(b\) are the formal fit uncertainties. The scatter \(\sigma\) is the standard deviation of the retained residuals after iterative \(3\sigma\) clipping.}
\end{table}

\subsection{Galactic Cepheid sample and photometry}
\label{subsec:mw_sample_photometry}

Our Galactic parent sample is drawn from the catalog of 3640 Cepheids
compiled by \citet{2021AcA....71..205P}. We retain F, 1O, F1O, and 1O2O Cepheids and construct seven-band optical-to-infrared SEDs from \(G_{\rm BP}\), \(G\), \(G_{\rm RP}\), \(J\), \(H\), \(K_s\), and
\(W1\) photometry.
Photometry blueward of \(G_{\rm BP}\), such as the \(u\)- and \(v\)-band measurements from SkyMapper DR4 \citep{2024PASA...41...61O}, can help break the degeneracy between \(T_{\rm eff}\) and \(\afive\).
However, given the larger pulsation amplitudes at these wavelengths, reliable intensity-mean magnitudes require good phase coverage.
Only a few hundred Cepheids in our sample have sufficient coverage in these bands.
Most lie along low-extinction sightlines because many heavily reddened Cepheids are too faint to detect in these bands.
We therefore do not use these bands in the present SED fits, although well-sampled photometry at shorter wavelengths would provide additional constraints on \(T_{\rm eff}\) and \(\afive\) in future analyses.

The \gaia\ measurements are intensity-mean magnitudes from the Gaia DR3 \texttt{vari\_cepheid} catalog \citep{2023gaia_ceph}, available
for 3046 Cepheids. For \(JHK_s\), we preferentially adopt literature intensity-mean
magnitudes from \citet{2018ApJ...852...78W} and
\citet{2024AandA...683A.234B}, used for 269 and 62 Cepheids in our
sample, respectively. \citet{2018ApJ...852...78W} compiled
measurements from several previous studies
\citep[e.g.,][]{2007MNRAS.379..723V,2011ApJS..193...12M,2011A&A...534A..94S}
and transformed them to the 2MASS photometric system. For the remaining
Cepheids, we use single-epoch \twomass\ photometry cross-matched to
the parent sample within \(1\) arcsec \citep{skrutskie2006}, providing
measurements for 2693 Cepheids.

The \(W1\) photometry is assembled from products of the Wide-field Infrared Survey Explorer (WISE), including unWISE, AllWISE, and WISE All-Sky measurements cross-matched to the parent sample within \(1\) arcsec \citep{wright2010,2013wise.rept....1C,2019ApJS..240...30S}. Because the
unWISE coadds combine multiple exposures acquired over multiple epochs,
they reduce the sensitivity to pulsation phase and are treated as
approximately phase-averaged measurements. However, the unWISE
photometric pipeline is optimized for fainter sources and can be
affected by systematic biases at the bright end, where the WISE images
begin to saturate. We therefore adopt unWISE photometry for sources with
\(W1_{\mathrm{unWISE}}>8.25\) mag and AllWISE photometry for brighter
sources. For sources brighter than \(W1=8\) mag in the
ecliptic-longitude ranges affected by the WISE Post-Cryo observations,
we replace the AllWISE measurement with the WISE All-Sky photometry.
The unWISE fluxes are converted to Vega magnitudes, and a correction of
\(-0.024\) mag is then applied to remove their systematic offset
relative to AllWISE \citep{2025ApJS..278...57S}. The final \(W1\)
photometry comprises unWISE, AllWISE, and WISE All-Sky measurements for
2161, 356, and 432 Cepheids, respectively.

When only single-epoch \twomass\ measurements are available, pulsation
phase must be taken into account. For F Cepheids, we use
the light-curve templates of \citet{2025AandA...698A..97B} to estimate
the mean \(JHK_s\) magnitudes. The phase correction is
anchored to the \gaia\ \(G_{\rm RP}\) epoch of maximum light. For a \twomass\ observation at epoch \(t_{\mathrm{2MASS}}\), the
corresponding template phase is
\begin{equation}
\phi_{\mathrm{2MASS}}
=
\left[
\frac{t_{\mathrm{2MASS}}-t_{\max,RP}}{P}
+
\phi_{\max,RP}^{\mathrm{tpl}}
\right]\bmod 1 ,
\label{eq:2mass_phase}
\end{equation}
where \(t_{\max,RP}\) is the Gaia \(G_{\rm RP}\) epoch of maximum
light, \(P\) is the pulsation period, and
\(\phi_{\max,RP}^{\mathrm{tpl}}\) is the maximum-light phase in the template
\(G_{\rm RP}\) band. The phase-corrected estimate of the mean magnitude in band \(X=J,H,K_s\) is
\begin{equation}
\langle m_X\rangle_{\mathrm{corr}}
=
m_{X,{\mathrm{2MASS}}}
-
\left[
T_X(\phi_{\mathrm{2MASS}})-\langle T_X\rangle
\right],
\label{eq:jhk_phasecorr}
\end{equation}
where \(T_X(\phi)\) is the template light curve in band \(X\), and
\(\langle T_X\rangle\) is its mean magnitude.

\begin{figure*}[t]
\centering
\includegraphics[width=\textwidth]
{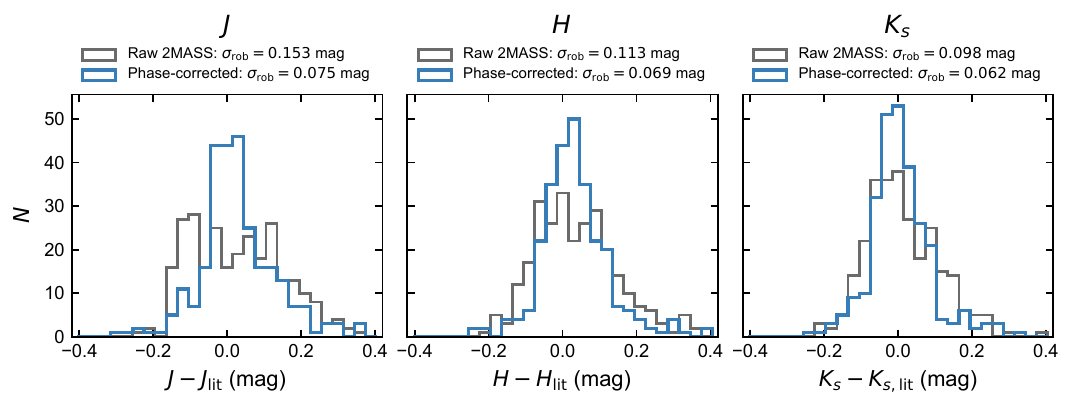}
\caption{Assessment of the \(JHK_s\) phase correction using 273
F Cepheids with both single-epoch \twomass\ measurements
and literature intensity-mean magnitudes. The gray and blue outlines
show the residual distributions
before and after phase correction, respectively.}
\label{fig:jhk_phasecorr}
\end{figure*}

We assess the performance of the phase correction using 273 F
Cepheids with both single-epoch \twomass\ measurements and literature
intensity-mean magnitudes. For each band \(X\), we define the residual as
\(\Delta m_X=m_X-\langle m_X\rangle_{\rm lit}\) and quantify its
dispersion using the robust scatter
\(\sigma_{\rm rob}=1.4826\,{\rm MAD}\), where MAD is the median absolute
deviation. The phase correction reduces the robust scatter from
\(0.153\) to \(0.075\) mag in \(J\), from \(0.113\) to \(0.069\) mag in
\(H\), and from \(0.098\) to \(0.062\) mag in \(K_s\)
(Fig.~\ref{fig:jhk_phasecorr}).

We apply this phase correction only to single-epoch \(JHK_s\)
measurements of F Cepheids. We do not correct the \(JHK_s\)
measurements of 1O or multimode Cepheids because the available
templates provide limited improvement for 1O Cepheids
\citep{2016MNRAS.458.3705B} and are unavailable for multimode
Cepheids. Similarly, we do not phase-correct the \(W1\) measurements
because no suitable template is currently available in this band.
The smaller pulsation amplitudes of 1O and multimode Cepheids, as well
as the lower amplitude in \(W1\), reduce the impact of random pulsation
phase on these measurements. For all measurements without explicit phase correction, we estimate the
associated phase uncertainty and include it in quadrature when
constructing the effective uncertainty used in the likelihood.

We construct the effective uncertainty for each measurement by adding
the relevant additional uncertainty terms in quadrature to the reported
measurement uncertainty. For the Gaia \(G_{\rm BP}\), \(G\), and
\(G_{\rm RP}\) intensity-mean magnitudes, we impose a minimum
uncertainty of \(0.002\) mag to prevent extremely small formal
uncertainties from dominating the SED inference.

For phase-corrected single-epoch 2MASS measurements of F Cepheids, we
add empirical phase-correction uncertainties of \(0.040\), \(0.030\),
and \(0.020\) mag in \(J\), \(H\), and \(K_s\), respectively, in
quadrature to the reported uncertainties. These terms account for
residual uncertainties caused by imperfect template correction and
uncertainties in the pulsation phase. As shown in
Sect.~\ref{subsec:fit_quality}, the normalized residuals in
\(J\), \(H\), and \(K_s\) have robust scatters close to unity after
including these additional terms, supporting the adopted uncertainty
model.

For single-epoch \(JHK_s\) measurements of 1O and multimode Cepheids
without phase correction, we account for random-phase variability by
adding an uncertainty of \(A_X/(2\sqrt{2})\) in quadrature, where
\(A_X\) is the peak-to-peak amplitude in band \(X\). This approximation
assumes sinusoidal variability sampled at uniformly distributed random
phases.

We estimate the near-infrared amplitudes using published
near-infrared-to-\(I\)-band amplitude ratios. Using LMC Cepheids with
both OGLE \(I\)-band and Gaia \(G_{\rm RP}\)-band amplitudes, we find a
median amplitude ratio of \(A_I/A_{G_{\rm RP}}=0.95\). We therefore
estimate \(A_I\) from \(A_{G_{\rm RP}}\) and subsequently derive
\(A_X\) using the adopted \(JHK_s\)-to-\(I\) amplitude ratios. The
ratios are taken from Table~3 of \citet{2016MNRAS.458.3705B} for 1O
and 1O2O Cepheids and from Table~2 of
\citet{2005PASP..117..823S} for F1O Cepheids.

Following \citet{2025ApJS..278...57S}, we estimate the \(W1\)
peak-to-peak amplitude as
\(A_{W1}=0.32A_{G_{\rm BP}}\). We account for the pulsation variability
associated with the effective epoch sampling of different WISE products
by adding \(0.11A_{W1}\), \(0.25A_{W1}\), and
\(A_{W1}/(2\sqrt{2})\) in quadrature to the reported uncertainties of
the unWISE, AllWISE, and WISE All-Sky measurements, respectively.

After assembling the photometry and effective uncertainties, we apply
band-specific quality criteria. We require \(G_{\rm BP}<20.3\) mag
because Gaia \(G_{\rm BP}\) photometry becomes systematically brighter
at the faint end \citep{2021AandA...649A...3R,2025ApJ...981..179W}.
For single-epoch 2MASS \(JHK_s\) measurements, we require
\texttt{ph\_qual} values of A--D and \texttt{cc\_flg}=0. For AllWISE
and WISE All-Sky \(W1\) measurements, we require \texttt{ph\_qual}
values of A--C and \texttt{cc\_flags}=0. We retain sources with valid
measurements in at least six of the seven bands, resulting in 2591
Cepheids for the initial SED inference.

\subsection{SED model and posterior inference}
\label{subsec:sed_fitting}

We model the optical-to-infrared SEDs using the MARCS-based spectra
from the updated BOSZ \(R\simeq500\) stellar-atmosphere grid
\citep{2008A&A...486..951G,2024AandA...688A.197M}. The grid covers
\(4000\leq\teff\leq7500\) K in steps of 250 K,
\(0.5\leq\logg\leq3.5\) in steps of 0.5 dex, and
\(-1.5\leq\mh\leq0.5\) in steps of 0.25 dex. These ranges
are chosen to encompass the atmospheric parameters expected for
Galactic Cepheids. We adopt
\([\alpha/\mathrm{M}]=[\mathrm{C/M}]=0\) and a microturbulent velocity
of \(4~\mathrm{km\,s^{-1}}\). At each sampled combination of
\(\teff\), \(\logg\), and \(\mh\), we identify the
tetrahedron of the BOSZ grid that contains the sampled point and
linearly interpolate the spectrum from the four atmosphere models at
its vertices. Sampling is restricted to the atmosphere-grid domain,
so no extrapolation is performed.

Interstellar extinction is modeled using the extinction law of
\citet[][hereafter G23]{2023ApJ...950...86G}. We use \(\av\) and
\(\rv\) only as the native coordinates of the G23 parameterization,
with \(k_\lambda(\rv)\equiv A(\lambda)/\av\). To ensure that the
inferred extinction parameters have unambiguous definitions
independent of the stellar spectrum and passband transmission curve, we
reparameterize the G23 law in terms of the monochromatic quantities
\begin{equation}
\begin{aligned}
\afive
&\equiv A(550\,{\rm nm})
= \av k_{550}(\rv),\\
\rfive
&\equiv
\frac{A(550\,{\rm nm})}
{A(440\,{\rm nm})-A(550\,{\rm nm})}\\
&=
\frac{k_{550}(\rv)}
{k_{440}(\rv)-k_{550}(\rv)} .
\end{aligned}
\label{eq:monochromatic_extinction}
\end{equation}
Each curve is then normalized as
\(A(\lambda)/\afive=k_\lambda(\rv)/k_{550}(\rv)\).

Defining
\(
\Phi=
(\teff,\logg,\mh,\afive,\rfive),
\)
the reddened stellar surface spectrum is
\begin{equation}
F_{\lambda,\mathrm{red}}(\Phi)
=
F_{\lambda,\mathrm{BOSZ}}
(\teff,\logg,\mh)
10^{-0.4A_\lambda(\afive,\rfive)},
\label{eq:reddened_spectrum}
\end{equation}
where \(F_{\lambda,\mathrm{BOSZ}}\) is the emergent surface flux of
the interpolated atmosphere model.

Synthetic photometry is computed in
\(G_{\rm BP}\), \(G\), \(G_{\rm RP}\), \(J\), \(H\), \(K_s\), and
\(W1\) using passband transmission curves from the Spanish Virtual Observatory (SVO) Filter Profile Service \citep{2024AandA...689A..93R}. We adopt the Hubble Space Telescope CALSPEC Vega
spectrum \texttt{alpha\_lyr\_stis\_012.fits} as the photometric
reference \citep{2014AJ....147..127B}. For a passband with transmission curve
\(S_X(\lambda)\), the detector-response weight is defined as
\begin{equation}
w_X(\lambda)=
\begin{cases}
\lambda,
& \text{photon-counting},\\[2mm]
1,
& \text{energy-counting}.
\end{cases}
\label{eq:band_integral}
\end{equation}
The Gaia and 2MASS passbands are treated as photon-counting systems,
whereas WISE is treated as an energy-counting system. The model magnitude in passband \(X\) is
\begin{equation}
\begin{aligned}
m_{X,\mathrm{mod}}
={}&
-2.5\log_{10}
\left[
\frac{
\int F_{\lambda,\mathrm{red}}(\Phi)
S_X(\lambda)w_X(\lambda)\,{\rm d}\lambda
}{
\int F_{\lambda,\mathrm{Vega}}(\lambda)
S_X(\lambda)w_X(\lambda)\,{\rm d}\lambda
}
\right]
\\
&{}
-5\log_{10}(R/D).
\end{aligned}
\label{eq:model_magnitude}
\end{equation}
Here,
\(\log(R/D)\) is the logarithmic angular radius that controls the overall SED flux normalization.

To accelerate posterior sampling, we precompute the
passband-integrated reddened model fluxes on a grid in \(\afive\) and
\(\rfive\) for each atmosphere-grid spectrum. The extinction grid
spans \(0\leq\afive\leq20\) mag with a spacing of 0.02 mag and
\(2.315\leq\rfive\leq5.496\), corresponding to the native G23 range
\(2.3\leq \rv\leq5.6\). The interior \(\rfive\) spacing is 0.02, with
the exact transformed values retained at the boundaries. During
sampling, the precomputed band integrals are linearly interpolated
between adjacent extinction-grid nodes, so \(\afive\) and \(\rfive\)
remain continuous parameters.

The SED likelihood is evaluated in magnitude space,
\begin{equation}
\ln\mathcal{L}_{\mathrm{SED}}
=
-\frac{1}{2}
\sum_X
\left[
\frac{m_{X,\mathrm{obs}}-m_{X,\mathrm{mod}}}
     {\sigma_{X,\mathrm{eff}}}
\right]^2
+\mathrm{const.},
\label{eq:sed_likelihood}
\end{equation}
where the effective uncertainty is
\begin{equation}
\sigma_{X,\mathrm{eff}}^2
=
\sigma_{X,\mathrm{rep}}^2+
\sigma_{X,\mathrm{add}}^2,
\label{eq:effective_uncertainty}
\end{equation}
with \(\sigma_{X,\mathrm{rep}}\) denoting the reported photometric
uncertainty and \(\sigma_{X,\mathrm{add}}\) the measurement-specific
additional uncertainty defined in
Sect.~\ref{subsec:mw_sample_photometry}. Depending on the data source, this additional uncertainty term
represents the contribution from the Gaia uncertainty floor, the
empirical uncertainty of the 2MASS phase correction, or the uncertainty
associated with random pulsation phase and effective epoch sampling.

The primary constraint on the intrinsic SED is the empirical LMC
PC prior calibrated in Sect.~\ref{subsec:lmc_pc}. For each sampled
parameter set, we compute the intrinsic colors
\((G_{\rm BP}-G_{\rm RP})_0\),
\((G_{\rm RP}-J)_0\),
\((G_{\rm RP}-H)_0\), and
\((G_{\rm RP}-K_s)_0\), and compare them with the corresponding
PC-relation predictions at the adopted pulsation period. If \(\Delta\boldsymbol{C}\) is the four-dimensional residual
vector and \(\boldsymbol{\Sigma}_{\rm PC}\) is the family-dependent
empirical residual covariance matrix, the PC prior is
\begin{equation}
\ln p_{\rm PC}
=
-\frac{1}{2}
\Delta\boldsymbol{C}^{\mathsf T}
\boldsymbol{\Sigma}_{\rm PC}^{-1}
\Delta\boldsymbol{C}
+\mathrm{const.}
\label{eq:pc_prior}
\end{equation}
This multivariate prior accounts for both the scatter in and covariance
among the four PC residuals. By jointly constraining the intrinsic
colors expected at a given pulsation period, it provides an independent
constraint on the intrinsic SED and thereby helps reduce the
\(\teff\)--\(\afive\) degeneracy.

Because the optical-to-infrared SED is only weakly sensitive to
\(\logg\) and \(\mh\), these parameters are poorly constrained by the
photometry alone. We additionally adopt weaker empirical priors on \(\logg\) and \(\mh\).
For the \(\logg\) prior, we adopt the Cepheid period--flux-weighted gravity relation
\citep{2020AandA...640A.113G}:
\begin{equation}
\begin{aligned}
\logg=
-0.80\log P_F+3.43+
4\log_{10}\left(\frac{\teff}{10^4\,{\rm K}}\right),\\
\sigma_{\logg}=0.16~{\rm dex}.
\end{aligned}
\label{eq:gravity_prior}
\end{equation}
Here \(P_F\) is the fundamental-mode period. For 1O family
Cepheids, we adopt the fundamentalized period following
\citet{2024ApJ...970L..14P}.

The \(\mh\) prior adopts the Galactic metallicity
gradient measured by the Cepheid Metallicity in the Leavitt Law (C-MetaLL) survey
\citep{2024AandA...690A.246T}:
\begin{equation}
\mh
=
-0.064
\left(
\frac{R_{\rm GC}}{\rm kpc}
\right)
+0.530,
\qquad
\sigma_{\mh}=0.11~{\rm dex}.
\label{eq:metallicity_prior}
\end{equation}
The Galactocentric radius, \(R_{\rm GC}\), is calculated using the
external distances of \citet{2025ApJ...981..179W}. These distances
enter the SED inference only through the metallicity prior. For the 29 Cepheids
without an \(R_{\rm GC}\) estimate, we instead adopt
\(\mh=0.0\) with a dispersion of 0.11 dex.

The full posterior is
\begin{equation}
\ln p(\Theta|\boldsymbol{m})
=
\ln\mathcal{L}_{\mathrm{SED}}
+\ln p_{\rm PC}
+\ln p_{\logg}
+\ln p_{\mh}
+\ln p_{\rm bounds},
\label{eq:posterior}
\end{equation}
where
\(\Theta=(\teff,\logg,\mh,\afive,\rfive,\log(R/D))\)
denotes the sampled parameter vector, \(\boldsymbol{m}\) denotes the
observed photometric magnitudes, and \(p_{\rm bounds}\) is constant within the allowed parameter
ranges and zero outside them.

We sample the posterior independently for each Cepheid using the affine-invariant ensemble sampler \texttt{emcee} \citep{emcee2013}, initially with 32 walkers and 10000 steps, discarding the first 1000 steps as burn-in. We estimate the integrated autocorrelation time, \(\tau\), from the unthinned post-burn-in chain and require its length to exceed \(50\tau\) for every sampled parameter. Sources that do not satisfy this criterion are rerun with progressively longer chains until convergence is achieved. All retained chains are thinned by a factor of 10. Posterior medians are adopted as the fiducial estimates,
with the 16th and 84th percentiles defining their uncertainties.

After each posterior inference, we calculate the normalized residual
for each available passband at the posterior median solution,
\begin{equation}
r_X=
\frac{m_{X,\mathrm{obs}}-m_{X,\mathrm{mod}}}
     {\sigma_{X,\mathrm{eff}}},
\label{eq:normalized_residual}
\end{equation}
Measurements with \(|r_X|>3\) are removed, and the posterior inference
is then repeated. This process is iterated until no additional
photometric measurements are rejected. A Cepheid is retained in the
final SED sample only if valid photometry remains in at least six
passbands.

\section{Results}
\label{sec:results}
\subsection{SED inference results and parameter precision}
\label{subsec:fit_quality}

\begin{figure}[t]
\centering
\includegraphics[width=\hsize]{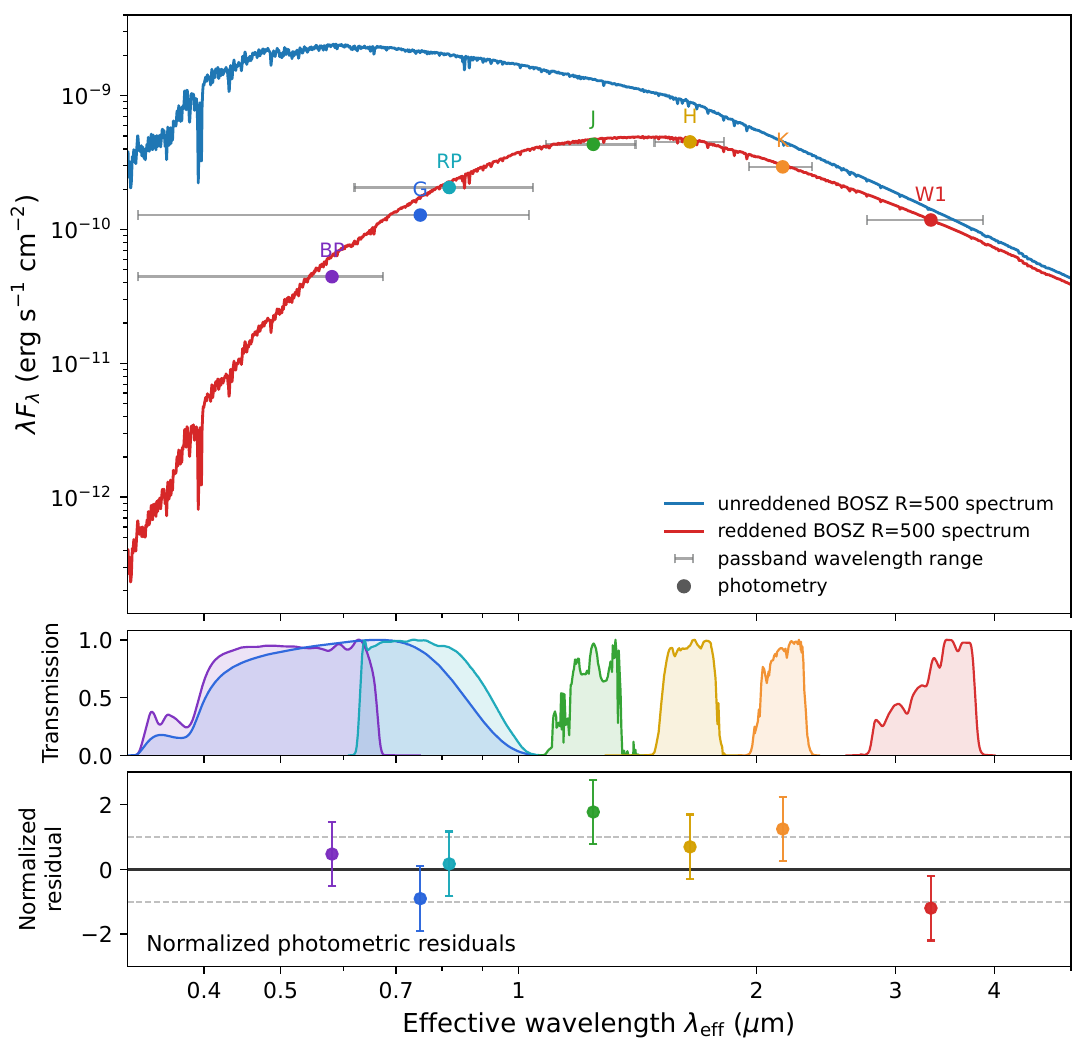}
\caption{Illustrative SED inference for V859 Cep. The upper panel shows the unreddened
and reddened MARCS-based BOSZ \(R\simeq500\) spectra evaluated at the
posterior median parameters, together with the observed
\(G_{\rm BP},G,G_{\rm RP},J,H,K_s,\) and \(W1\) photometry. Because the photometric points represent passband-integrated fluxes plotted at representative effective wavelengths, they are not expected to lie exactly on the monochromatic spectrum. The gray horizontal bars show the wavelength range of each passband. The middle panel shows
the passband transmission curves normalized to unit maximum.  The lower
panel shows the normalized magnitude residuals defined in
Eq.~(\ref{eq:normalized_residual}); the dotted lines indicate
\(r_X=\pm1\).}
\label{fig:sed-example-v859}
\end{figure}

\begin{figure}[t]
\centering
\includegraphics[width=\hsize]{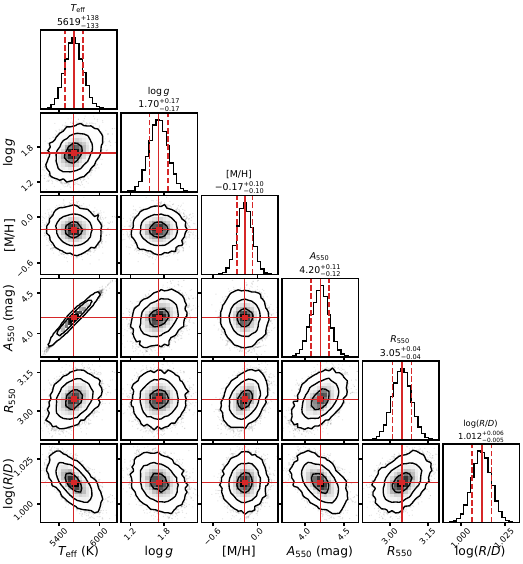}
\caption{Marginalized posterior distributions for the V859 Cep inference. The sampled
parameters are \(\teff\), \(\logg\), \(\mh\), \(\afive\), \(\rfive\),
and \(\log(R/D)\). Solid red lines indicate the posterior medians, while dashed red lines in the diagonal panels mark the 16th and 84th percentiles. The black contours enclose 39.3\%, 86.5\%,
and 98.9\% of the two-dimensional posterior probability.}
\label{fig:corner-v859}
\end{figure}

The final SED sample comprises 2410 Cepheids: 1478 F, 773 1O, 62 F1O, and 97 1O2O stars. Figure~\ref{fig:sed-example-v859} illustrates the SED inference for V859~Cep. The reddened spectrum evaluated at the posterior median parameters closely reproduces the observed seven-band photometry. For visualization, the SED is shown in flux space, whereas the likelihood is evaluated in magnitude space. Figure~\ref{fig:corner-v859} presents the corresponding six-dimensional posterior distributions and parameter covariances. In particular, \(\teff\) and \(\afive\) show the expected positive covariance.

We assess the band-by-band inference quality from the robust scatter of the final normalized residuals. The robust scatters for \(G_{\rm BP},G,G_{\rm RP},J,H,K_s,\) and \(W1\) are 0.608, 0.800, 0.810, 1.028, 0.945, 0.923, and 0.723, respectively. No value substantially exceeds unity, indicating that the adopted effective photometric uncertainties are not systematically underestimated. The values below unity in several passbands likely reflect a combination of conservative effective uncertainties and the exclusion of \(>3\sigma\) photometric outliers. In every passband, the median normalized residual is within \(0.36\sigma\), with no large band-dependent systematic offset between the observed and model photometry.

\begin{figure*}[t]
\centering
\includegraphics[width=\textwidth]{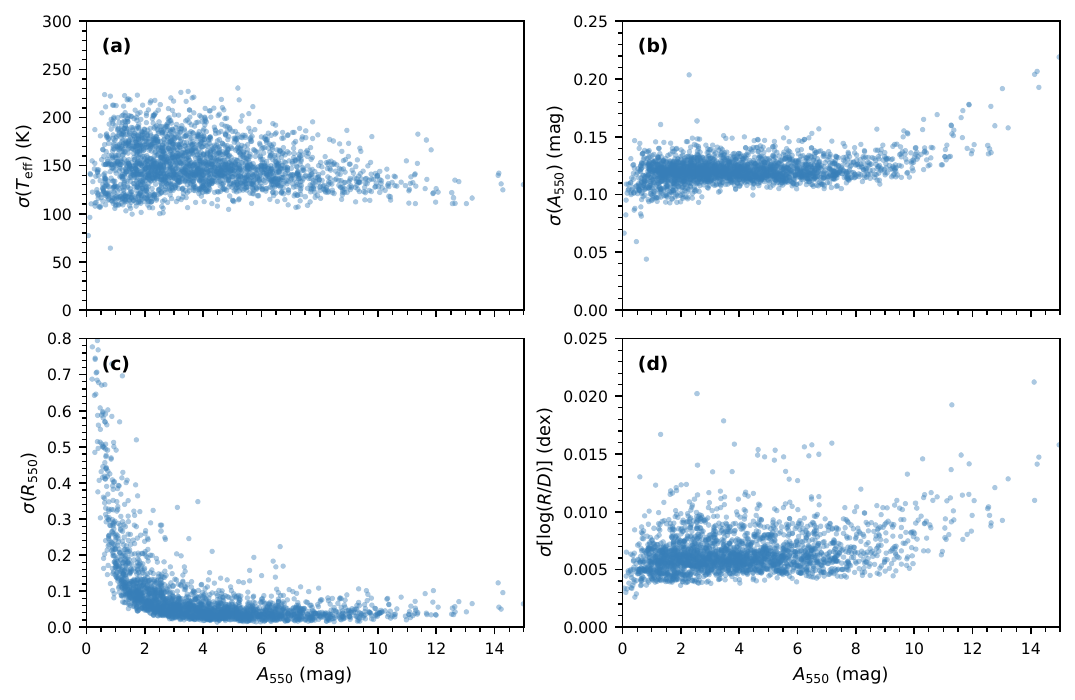}
\caption{Posterior parameter uncertainties as a function of inferred
\(\afive\) for all 2410 Cepheids.  The panels show
(a) \(\sigma(\teff)\), (b) \(\sigma(\afive)\),
(c) \(\sigma(\rfive)\), and (d) \(\sigma[\log(R/D)]\).}
\label{fig:param-errors}
\end{figure*}

We quantify posterior precision using \(\sigma(Q)=(Q_{84}-Q_{16})/2\), where \(Q_{16}\) and \(Q_{84}\) denote the 16th and 84th posterior percentiles. Across the full sample, the median posterior uncertainties are \(\sigma(\teff)=147\) K, \(\sigma(\afive)=0.120\) mag, \(\sigma(\rfive)=0.054\), and \(\sigma[\log(R/D)]=0.0061\) dex. We do not interpret the posterior uncertainties of \(\logg\) and \(\mh\) as fully data-driven precision estimates, because both parameters are substantially informed by the auxiliary priors described in Sect.~\ref{subsec:sed_fitting}. The precision of \(\rfive\) depends strongly on the amount of extinction. As shown in Fig.~\ref{fig:param-errors}, the uncertainties in \(\teff\), \(\afive\), and \(\log(R/D)\) vary only weakly across most of the inferred extinction range. By contrast, \(\sigma(\rfive)\) decreases systematically as \(\afive\) increases. This trend is expected because differences between extinction curves with different \(\rfive\) become more pronounced as the total extinction increases. At low extinction, these differences can be comparable to or smaller than the intrinsic-color scatter and photometric uncertainties, leaving \(\rfive\) weakly constrained. At higher extinction, the stronger wavelength-dependent signature across the optical-to-infrared SED provides greater leverage on \(\rfive\).

\begin{figure*}[t]
\centering
\includegraphics[width=\textwidth]{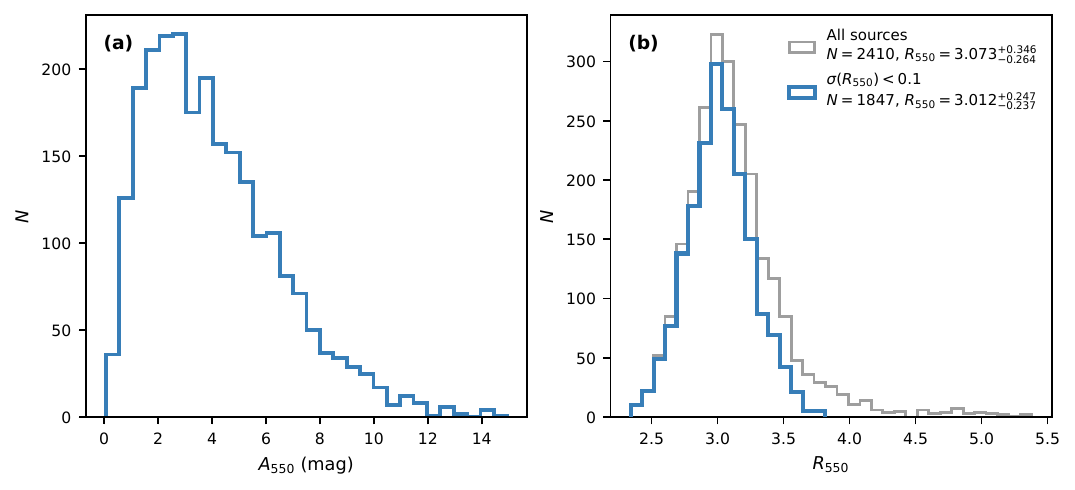}
\caption{Distributions of the posterior median extinction parameters.
Panel (a) shows the \(\afive\) distribution for all 2410 Cepheids.
Panel (b) compares the \(\rfive\) distribution of the full sample
(gray) with that of the 1847-source high-precision subset satisfying
\(\sigma(\rfive)<0.1\) (blue).  Histogram heights give source counts.
The legend in panel (b) reports the sample sizes and the medians with
their 16th--84th percentile intervals.}
\label{fig:extinction-parameter-distributions}
\end{figure*}

Figure~\ref{fig:extinction-parameter-distributions} summarizes the distributions of the posterior median extinction parameters. The inferred \(\afive\) values span 0.066--14.943 mag and show an asymmetric distribution, reflecting the broad range of dust columns sampled by the Galactic Cepheids. For the full sample, the posterior median \(\rfive\) estimates have a median and 16th--84th percentile interval of \(
\rfive=3.073^{+0.346}_{-0.264}
\). 

This distribution includes sources with weak \(\rfive\) constraints, especially along low-extinction sight lines. For the high-precision subset of 1847 Cepheids satisfying \(\sigma(\rfive)<0.1\), the \(\rfive\) distribution is approximately Gaussian, with \(\rfive=3.012^{+0.247}_{-0.237}\). No source in this subset has \(\rfive>4\); the largest posterior median value is 3.816.

Appendix~\ref{appendix:parameter-distributions} presents the posterior median distributions of the remaining sampled parameters, \(\teff\), \(\logg\), \(\mh\), and \(\log(R/D)\), separately for the two families. The 1O family is generally hotter and has higher \(\logg\) than the F family, whereas the \(\mh\) and \(\log(R/D)\) distributions overlap substantially. Because the period--flux-weighted gravity and metallicity-gradient priors substantially inform \(\logg\) and \(\mh\), respectively, these distributions should not be interpreted as independent measurements of the underlying Galactic Cepheid populations.

In addition to the six sampled parameters, we calculate the passband-integrated extinctions \(A_{G_{\rm BP}}, A_G, A_{G_{\rm RP}}, A_J, A_H, A_{K_s}, A_{W1},\) and \(\av\) for every posterior sample. For each passband \(X\), we obtain the extinction by integrating the intrinsic and reddened BOSZ spectra over the corresponding transmission curve:
\begin{equation}
A_X=-2.5\log_{10}
\left[
\frac{
\int F_{\lambda,{\mathrm{red}}}(\Phi)
S_X(\lambda)w_X(\lambda)\,{\rm d}\lambda
}{
\int F_{\lambda,{\mathrm{BOSZ}}}(\teff,\logg,\mh)
S_X(\lambda)w_X(\lambda)\,{\rm d}\lambda
}
\right].
\label{eq:posterior_band_extinction}
\end{equation}
We also derive the monochromatic color excess \(\efourfive=\afive/\rfive\) and the passband-integrated color excess \(\ebv\).

Table~\ref{tab:main_sed_catalog} lists ten representative catalog entries. The complete electronic catalog contains all 2410 Cepheids and provides the name, right ascension, declination, pulsation mode, and period for each source. It reports the 16th, 50th, and 84th percentiles of the six sampled parameters, the passband-integrated extinctions, and the color excesses.

\begin{table*}
\caption{Representative entries from the Milky Way Cepheid SED catalog.\label{tab:main_sed_catalog}}
\centering
\scriptsize
\setlength{\tabcolsep}{2.1pt}
\renewcommand{\arraystretch}{1.15}
\resizebox{\textwidth}{!}{%
\begin{tabular}{l D{.}{.}{3.6} D{.}{.}{3.6} c D{.}{.}{2.6} @{\hspace{7pt}} c D{.}{.}{1.10} D{.}{.}{2.10} D{.}{.}{2.10} D{.}{.}{1.10} D{.}{.}{1.10}}
\hline\hline
Name & \multicolumn{1}{c}{RA} & \multicolumn{1}{c}{Dec} & Mode & \multicolumn{1}{c}{\(P\)} & \multicolumn{1}{c}{\(\teff\)} & \multicolumn{1}{c}{\(\logg\)} & \multicolumn{1}{c}{\(\mh\)} & \multicolumn{1}{c}{\(\afive\)} & \multicolumn{1}{c}{\(\rfive\)} & \multicolumn{1}{c}{\(\log[(R/R_\odot)/(D/{\rm kpc})]\)} \\
 & \multicolumn{1}{c}{(deg)} & \multicolumn{1}{c}{(deg)} & & \multicolumn{1}{c}{(d)} & \multicolumn{1}{c}{(K)} & \multicolumn{1}{c}{(dex)} & \multicolumn{1}{c}{(dex)} & \multicolumn{1}{c}{(mag)} & & \multicolumn{1}{c}{(dex)} \\
\hline
AA Mon & 104.349 & -3.843 & F & 3.938119 & \(6017^{+126}_{-126}\) & 2.061^{+0.166}_{-0.159} & -0.272^{+0.102}_{-0.104} & 2.722^{+0.099}_{-0.097} & 3.258^{+0.062}_{-0.060} & 0.918^{+0.004}_{-0.004} \\
AB Vel & 154.967 & -56.310 & F & 6.245487 & \(5647^{+142}_{-131}\) & 1.824^{+0.166}_{-0.163} & -0.070^{+0.100}_{-0.100} & 3.538^{+0.119}_{-0.121} & 3.143^{+0.052}_{-0.051} & 1.033^{+0.007}_{-0.007} \\
AD Cru & 183.249 & -62.097 & F & 6.397233 & \(5651^{+123}_{-115}\) & 1.795^{+0.167}_{-0.165} & 0.073^{+0.100}_{-0.102} & 2.333^{+0.105}_{-0.108} & 3.510^{+0.087}_{-0.080} & 1.237^{+0.005}_{-0.005} \\
AE Vel & 144.214 & -53.033 & F & 7.133945 & \(5777^{+125}_{-125}\) & 1.819^{+0.160}_{-0.166} & -0.083^{+0.098}_{-0.102} & 2.060^{+0.107}_{-0.106} & 3.086^{+0.080}_{-0.081} & 1.329^{+0.005}_{-0.005} \\
AK Cep & 337.209 & 58.211 & F & 7.232612 & \(5824^{+112}_{-115}\) & 1.824^{+0.161}_{-0.165} & -0.174^{+0.102}_{-0.099} & 2.241^{+0.093}_{-0.099} & 3.194^{+0.064}_{-0.061} & 1.166^{+0.004}_{-0.004} \\
AM Cam & 54.084 & 62.287 & F & 3.997103 & \(5768^{+141}_{-143}\) & 1.999^{+0.169}_{-0.174} & -0.298^{+0.104}_{-0.113} & 2.997^{+0.115}_{-0.118} & 2.963^{+0.048}_{-0.046} & 0.861^{+0.006}_{-0.006} \\
AS Per & 64.945 & 48.953 & F & 4.971906 & \(5920^{+127}_{-113}\) & 1.973^{+0.163}_{-0.167} & -0.124^{+0.099}_{-0.101} & 2.180^{+0.101}_{-0.094} & 2.771^{+0.052}_{-0.052} & 1.433^{+0.004}_{-0.004} \\
AS Vul & 296.935 & 27.918 & F & 12.225181 & \(5404^{+128}_{-116}\) & 1.542^{+0.159}_{-0.160} & -0.047^{+0.094}_{-0.101} & 3.322^{+0.125}_{-0.125} & 2.989^{+0.063}_{-0.063} & 1.248^{+0.004}_{-0.004} \\
AU Cas & 13.804 & 64.261 & F & 5.615929 & \(5675^{+139}_{-138}\) & 1.852^{+0.166}_{-0.158} & -0.215^{+0.107}_{-0.112} & 3.179^{+0.115}_{-0.120} & 2.843^{+0.040}_{-0.043} & 1.002^{+0.006}_{-0.006} \\
AW Cas & 19.005 & 61.621 & F & 4.278259 & \(5857^{+151}_{-145}\) & 1.998^{+0.165}_{-0.166} & -0.158^{+0.103}_{-0.104} & 2.851^{+0.126}_{-0.130} & 3.033^{+0.094}_{-0.095} & 1.106^{+0.008}_{-0.008} \\
\hline
\end{tabular}
}%
\par\medskip
\parbox{\textwidth}{\footnotesize\textit{Notes.} RA and Dec denote right ascension and declination, respectively,
and are given in the International Celestial Reference System in
decimal degrees. The six
sampled parameters are reported as posterior
medians with 16th--84th percentile uncertainties. The displayed \(\log(R/D)\) uses \(R\) in \(R_\odot\) and \(D\) in kpc. The ten entries are the first alphabetically named sources with \(\sigma(\rfive)<0.1\). The complete 2410-source electronic catalog also provides Gaia DR3 identifiers, the passband-integrated extinctions and the color excesses.}
\end{table*}

\subsection{External comparisons of the inferred SED parameters}
\label{subsec:external_validation}

We assess the inferred SED parameters using independent comparisons
with spectroscopic analyses, pulsation models, literature reddening
estimates, three-dimensional dust maps, and open-cluster measurements. These comparisons test the consistency of the inferred effective
temperatures, extinctions, SED normalizations, and, most importantly,
\(\rfive\). Throughout this section,
differences are defined as
\(\Delta Q=Q_{\mathrm{SED}}-Q_{\rm ref}\). The values from our analysis correspond to the posterior medians, with
the 16th--84th percentile intervals adopted as their uncertainties.

We first compare the inferred \(\teff\) values with four independent
external determinations. The spectroscopic comparisons include the
multiphase temperatures from \citet{2018AJ....156..171L} and the
C-MetaLL I, VI, and VIII samples
\citep{2021MNRAS.508.4047R,2024AandA...690A.246T,
2026AandA...707A.142T}. For these spectroscopic samples, we retain only
Cepheids with at least three valid temperature epochs and adopt the mean of the available measurements, resulting in 63 and 95
common Cepheids, respectively. We further compare with two independent temperature determinations:
the pulsation-modeling framework Spectro-Photo-Interferometry of
Pulsating Stars (SPIPS; \citealt{2015AandA...584A..80M}) for 63 Galactic
Cepheids analyzed by \citet{2021AandA...656A.102T}, and the SED
analysis of 387 common Cepheids from \citet[][hereafter
G20]{2020AandA...635A..33G}.

\begin{figure*}[t]
\centering
\includegraphics[width=0.80\textwidth]{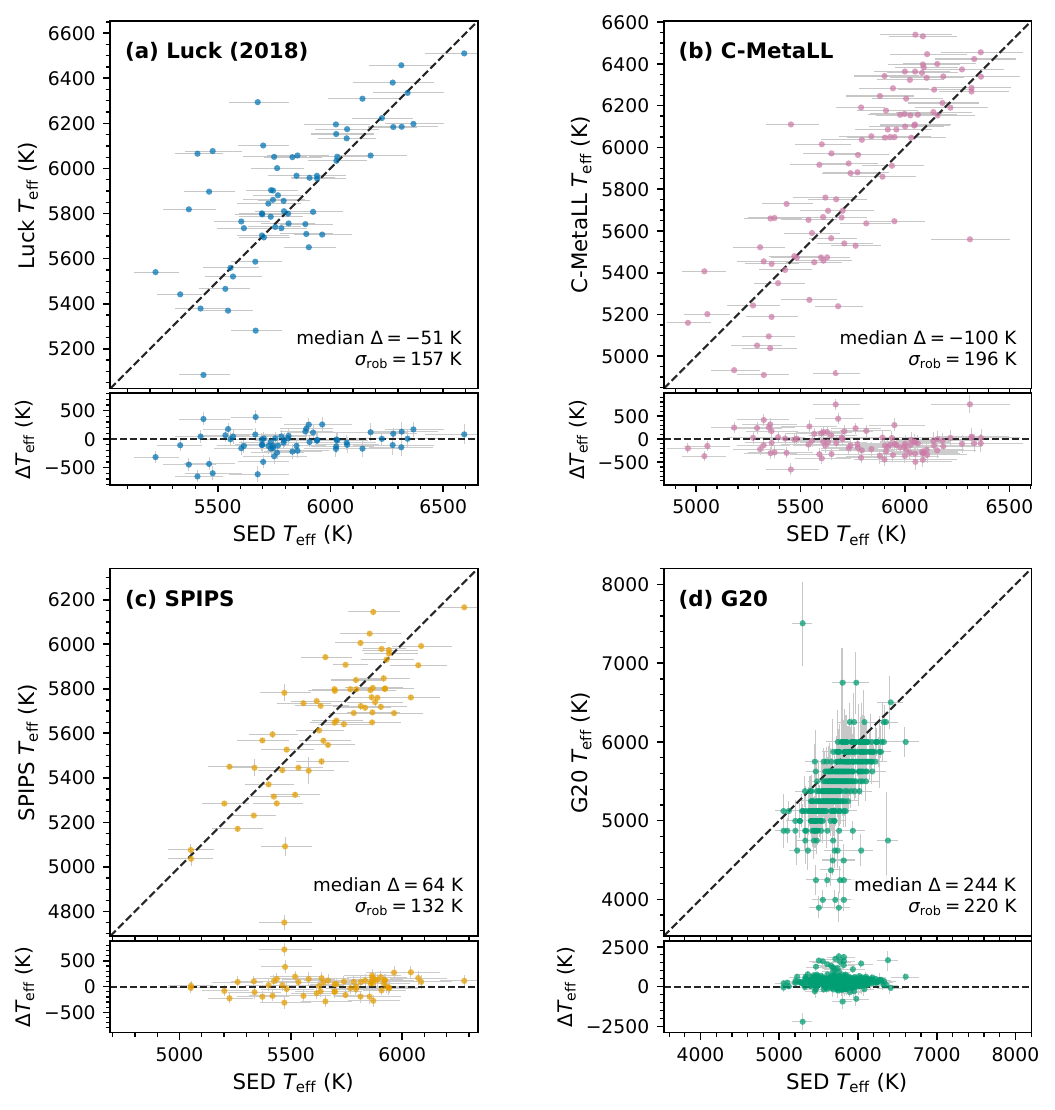}
\caption{Comparison of the inferred \(\teff\) values with four external determinations: (a) spectroscopy from \citet{2018AJ....156..171L}, (b) the combined C-MetaLL I, VI, and VIII spectroscopic samples, (c) SPIPS mean temperatures from \citet{2021AandA...656A.102T}, and (d) the photometric SED temperatures of G20. The upper panels show the external values against our inferred \(\teff\) values, with the black dashed lines marking the one-to-one relation. The lower panels show \(\Delta \teff=T_{\mathrm{eff},SED}-T_{\mathrm{eff},ref}\). Error bars are based on the SED posterior 16th--84th percentile intervals and the published uncertainties of the external measurements where available. No reference-temperature uncertainties are shown for the spectroscopic comparisons with \citet{2018AJ....156..171L} or C-MetaLL.}
\label{fig:teff-external}
\end{figure*}

Figure~\ref{fig:teff-external} compares our SED temperatures with these
four external determinations. Relative to the spectroscopic
temperatures of \citet{2018AJ....156..171L} and C-MetaLL, we find
median \(\Delta\teff\) values of \(-51\) and \(-100\) K, with robust
scatters of 157 and 196 K, respectively. For SPIPS, we obtain a median
\(\Delta\teff\) of \(64\) K, with a robust scatter of 132 K. These
results indicate that our temperature scale is broadly consistent with
independent spectroscopic and pulsation-based determinations.
The temperatures from our analysis and G20 also follow the same overall
trend across the sample, although a larger systematic offset is present.
For G20, we find a median \(\Delta\teff\) of \(244\) K, with a robust
scatter of \(220\) K.

\begin{figure}[t]
\centering
\includegraphics[width=0.80\columnwidth]{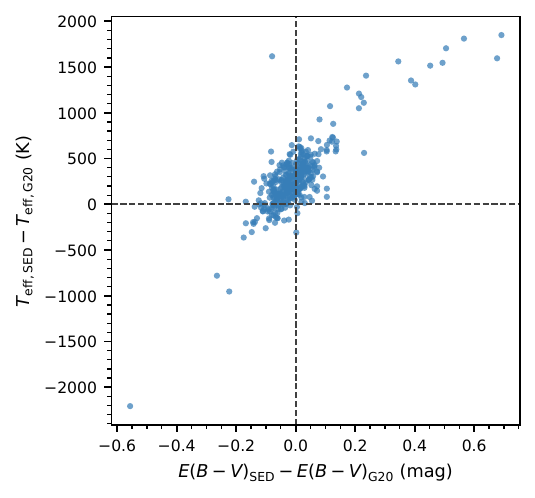}
\caption{Difference between the SED and G20 \(\teff\) values as a function of the corresponding difference in \(\ebv\) for the 387 common Cepheids. The dotted lines mark zero difference.}
\label{fig:g20-teff-ebv-differences}
\end{figure}

The temperature difference relative to G20 is strongly correlated with
the difference in \(\ebv\) between the two analyses.
Figure~\ref{fig:g20-teff-ebv-differences} shows that, among the
387 common Cepheids, \(\Delta \teff\) increases with
\(\Delta \ebv\), with a Pearson correlation coefficient
of \(r=0.833\). This behavior is consistent with the
temperature--extinction degeneracy in photometric SED fitting: a larger reddening generally requires a hotter intrinsic stellar
spectrum to reproduce a similar observed SED. The correlation therefore suggests that a substantial part of the temperature
difference between our results and G20 arises from the different
\(\ebv\) estimates used in the two analyses.

\begin{figure*}[t]
\centering
\includegraphics[width=0.80\textwidth]{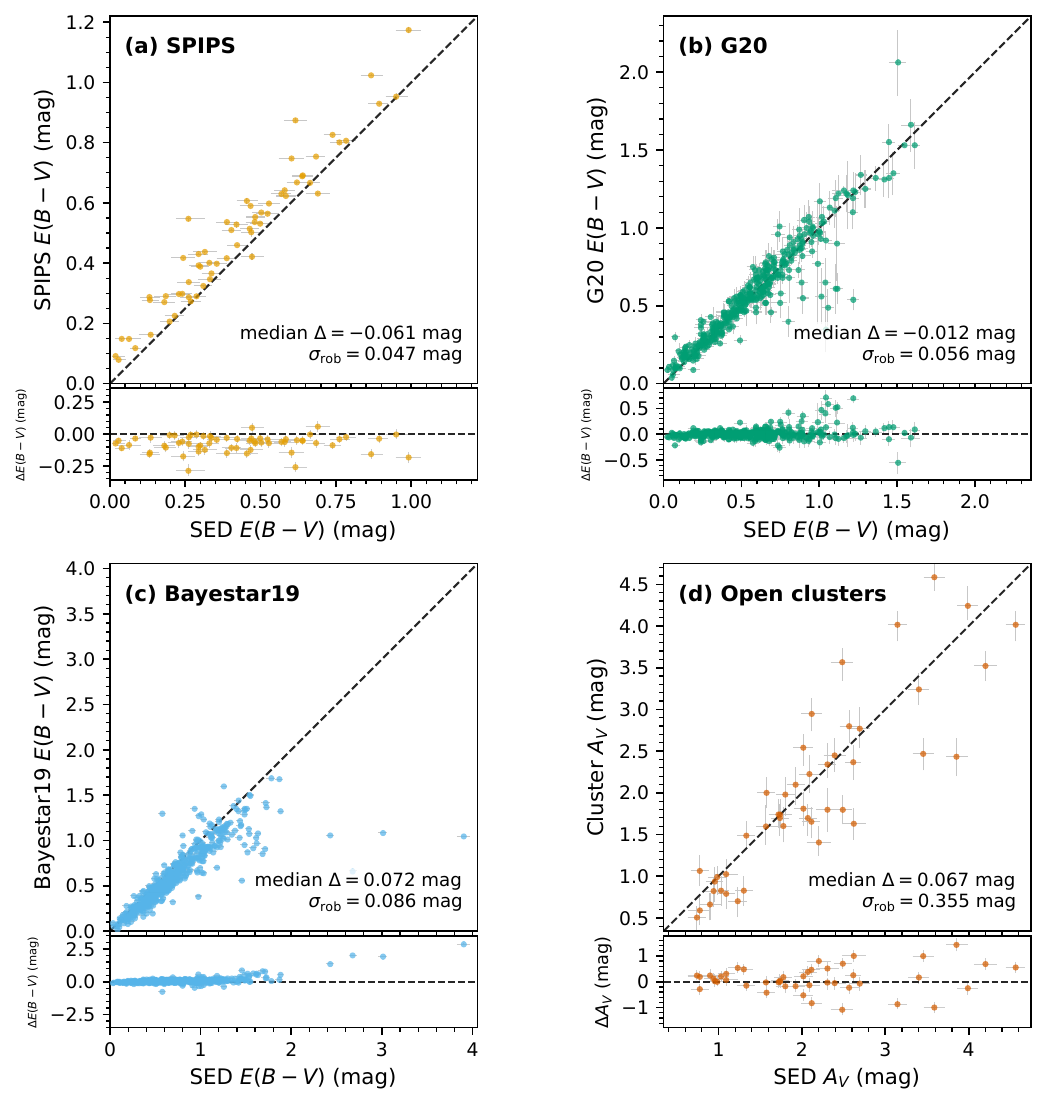}
\caption{External comparisons of the inferred extinction. Panels (a), (b), and
(c) show comparisons of the SED-inferred \(\ebv\) estimates with those from
SPIPS, G20, and the Bayestar19 three-dimensional dust map, respectively.
Panel (d) compares the SED \(\av\) values with the open-cluster
extinction estimates of \citet{2024AandA...686A..42H}; the associated
uncertainties correspond to their reported 16th--84th percentile
intervals for the 45 common Cepheids. The plotting conventions follow Fig.~\ref{fig:teff-external}.}
\label{fig:ebv-external}
\end{figure*}

We next compare the inferred extinction with external determinations.
For the 63 Cepheids in common with SPIPS, the two \(\ebv\)
estimates show good agreement, with a median
\(\Delta\ebv=-0.061\) mag, a robust scatter of \(0.047\) mag, and
Pearson \(r=0.964\). As shown in panel (a) of
Fig.~\ref{fig:ebv-external}, the two estimates exhibit a tight
correlation with only a small systematic offset. This offset may partly reflect differences in the adopted
stellar-atmosphere models and extinction laws, as SPIPS uses ATLAS9 stellar atmospheres
\citep{2003IAUS..210P.A20C} together with the
\citet{fitzpatrick1999} extinction law and a fixed \(\rv=3.1\). For the 387 Cepheids in common with G20, we find
\(\mathrm{median}(\Delta\ebv)=-0.012\) mag, with a robust scatter of
\(0.056\) mag and Pearson \(r=0.940\) (see panel (b) of
Fig.~\ref{fig:ebv-external}). The G20 \(\ebv\) values were primarily
adopted from the literature compilation of
\citet{2018AandA...619A...8G}, with
\citet{1995IBVS.4148....1F} providing the largest contribution.

We further compare our inferred \(\ebv\) values with the Bayestar19
three-dimensional dust map \citep{2019ApJ...887...93G}. Since the map
provides cumulative reddening as a function of distance, we query it at
the extinction-corrected distances derived from the period--luminosity--
metallicity (PLZ) relations of \citet{2025ApJ...981..179W}. We
preferentially use \(W1\)-based distances, adopting \(K_s\)-based
distances when \(W1\) measurements are unavailable. The passband
extinctions used for the distance corrections are calculated from the
posterior samples described in Sect.~\ref{subsec:fit_quality}. Among
the 2410 Cepheids, 2200 have \(W1\)-based distances and 210 have
\(K_s\)-based distances. After applying the Bayestar19
\texttt{reliable\_dist} criterion, 497 Cepheids are retained for the
comparison. The map-native reddening is converted to \(\ebv\) using
\(\ebv=0.883\,E_{\mathrm{Bayestar}}\) from
\citet{2019ApJ...887...93G}. We obtain
\(\mathrm{median}(\Delta\ebv)=0.072\) mag, with a robust scatter of
\(0.086\) mag and Pearson \(r=0.846\). The comparison is shown in
panel (c) of Fig.~\ref{fig:ebv-external}. The two estimates show good
overall agreement, although a modest systematic offset remains. This
offset may partly reflect the approximate conversion between
\(E_{\mathrm{Bayestar}}\) and \(\ebv\), as the factor of 0.883 was not
calibrated specifically for our Cepheid sample.

As an additional test, we compare our extinction estimates with
open-cluster extinction measurements. We combine the open-cluster
Cepheid samples of \citet{2024AJ....168...34W} and
\citet{2023AandA...672A..85C}, removing duplicate Cepheids to obtain a
sample of 51 unique open-cluster Cepheids. Among these, 45 have both an
SED-inferred \(\av\) estimate and a matched cluster extinction from
\citet{2024AandA...686A..42H} and are included in the comparison.
Cepheids associated with open clusters are expected to experience
similar foreground extinction to their host clusters because they share
approximately the same distance and sight line. The cluster
extinctions were derived from Gaia color--magnitude diagrams using
PARSEC isochrones \citep{2012MNRAS.427..127B} and the extinction law of \citet{cardelli1989},
assuming \(\rv=3.1\). For the 45 common Cepheids, we find a median
\(\Delta\av=0.067\) mag, with a robust scatter of \(0.355\) mag and
Pearson \(r=0.876\). The comparison is shown in panel (d) of
Fig.~\ref{fig:ebv-external}. To assess whether the observed
differences are consistent with the internal extinction variations
within clusters, we compare the residuals with
\(\mathrm{diffAV50}\), the 50th percentile of the approximate
\(V\)-band differential extinction within each cluster. For 44 of the
45 Cepheids,
\(
|\Delta A_V|\leq \mathrm{diffAV50},
\)
The only exception is X~Lac, for which the extinction difference is
approximately \(1.78\) times the \(\mathrm{diffAV50}\) value of its host
cluster.

\begin{figure*}[t]
\centering
\includegraphics[width=0.80\textwidth]{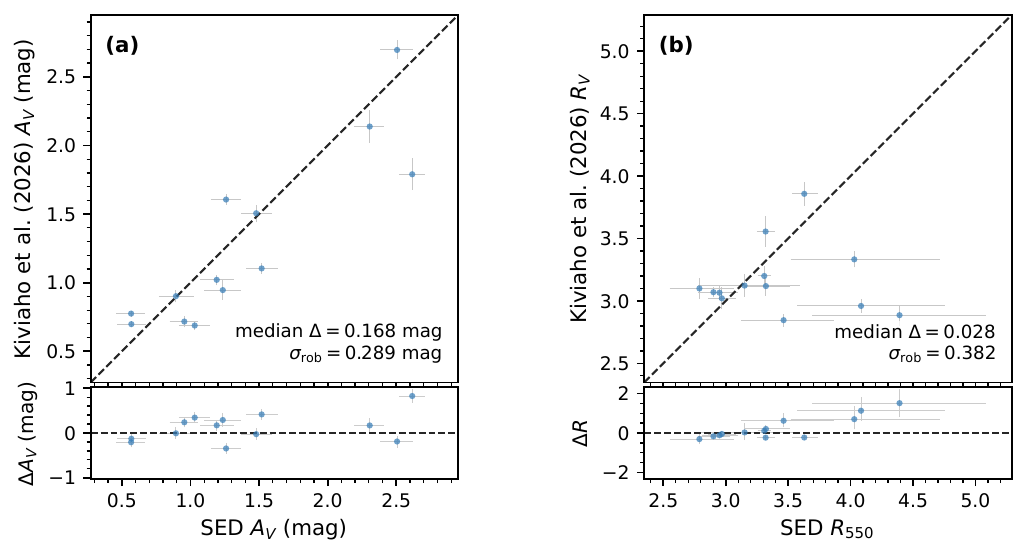}
\caption{Comparison of the extinction parameters for the 13 Cepheids in common with \citet{2026AandA...715A.181K}. Panels (a) and (b) compare our \(\av\) and \(\rfive\) estimates with their \(\av\) and \(\rv\) values, respectively. The plotting conventions follow Fig.~\ref{fig:teff-external}.}
\label{fig:kiviaho-extinction}
\end{figure*}

A complementary external comparison is provided by
\citet{2026AandA...715A.181K}, who derived \(A_V\) and \(R_V\) for
16 Galactic Cepheids by interpolating extinction measurements from
spectroscopically characterized neighboring field stars to each
Cepheid position. Their SED analysis also adopts the G23 extinction
law, and 13 Cepheids are common to the two samples. As shown in panel (a) of Fig.~\ref{fig:kiviaho-extinction}, their \(A_V\) estimates correlate
strongly with our passband-integrated \(\av\) values, with Pearson
\(r=0.887\). The median \(\Delta\av\) is \(0.168\) mag, with a robust
scatter of \(0.289\) mag. The remaining differences may arise from the adopted
stellar-atmosphere models, stellar-parameter constraints, and overall
analysis methodology. For the extinction-curve parameter, the full
sample has a median \(\rfive-R_V\) of \(0.028\) and a robust scatter
of \(0.382\). The four sources located in the lower-right region of
panel (b) show the largest discrepancies;
all have \(\av<1.25\) mag and relatively large
\(\sigma(\rfive)\) values of \(0.37\)--\(0.70\). After excluding these
poorly constrained sources, the remaining nine Cepheids show a positive
correlation, with Pearson \(r=0.806\), a median difference of
\(-0.116\), and a robust scatter of \(0.179\). The field-star approach
therefore provides a useful complement at low extinction, where
\(\rfive\) is less precisely constrained from the Cepheid SED.

\begin{figure*}[t]
\centering
\includegraphics[width=0.80\textwidth]{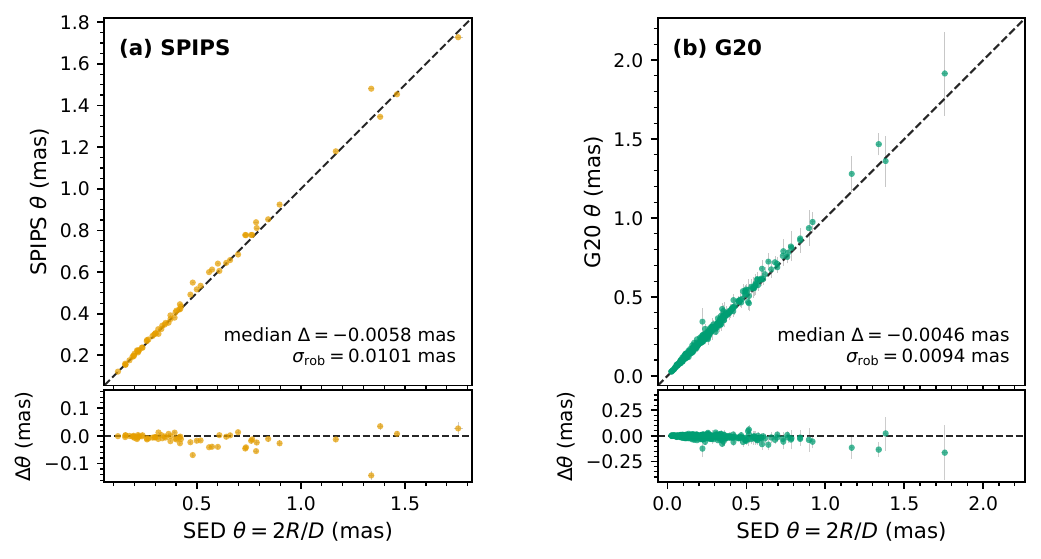}
\caption{Comparison of the SED angular diameters, \(\theta_{\mathrm{SED}}=2R/D\), with (a) the SPIPS mean angular diameters from \citet{2021AandA...656A.102T} and (b) the angular diameters predicted by G20. The plotting conventions follow Fig.~\ref{fig:teff-external}.}
\label{fig:theta-external}
\end{figure*}

We next test the angular normalization inferred from the SED through the
corresponding angular diameter \(\theta_{\mathrm{SED}}=2R/D\). We derive
\(\theta_{\mathrm{SED}}\) by transforming the posterior samples of
\(\log(R/D)\). Figure~\ref{fig:theta-external} compares these angular diameters with the SPIPS and G20 determinations. For the 63 Cepheids in common with SPIPS, we find a median
\(\Delta\theta=-0.0059\) mas, with a robust scatter of \(0.0101\) mas
and Pearson \(r=0.998\). Among these Cepheids, 23 have interferometric angular-diameter measurements included as model inputs,
while the remaining angular diameters are constrained through the
combination of photometry, radial velocities, temperatures, and
pulsation modeling. For the 387 Cepheids in common with G20, we find a median
\(\Delta\theta=-0.0046\) mas, with a robust scatter of \(0.0093\) mas
and Pearson \(r=0.997\). The G20 angular diameters are derived from
stellar luminosities, effective temperatures, and adopted distances. Both comparisons show an almost one-to-one correspondence and provide
an independent validation of the angular normalization inferred from
our SED analysis.

\begin{figure*}[t]
\centering
\includegraphics[width=0.8\textwidth]{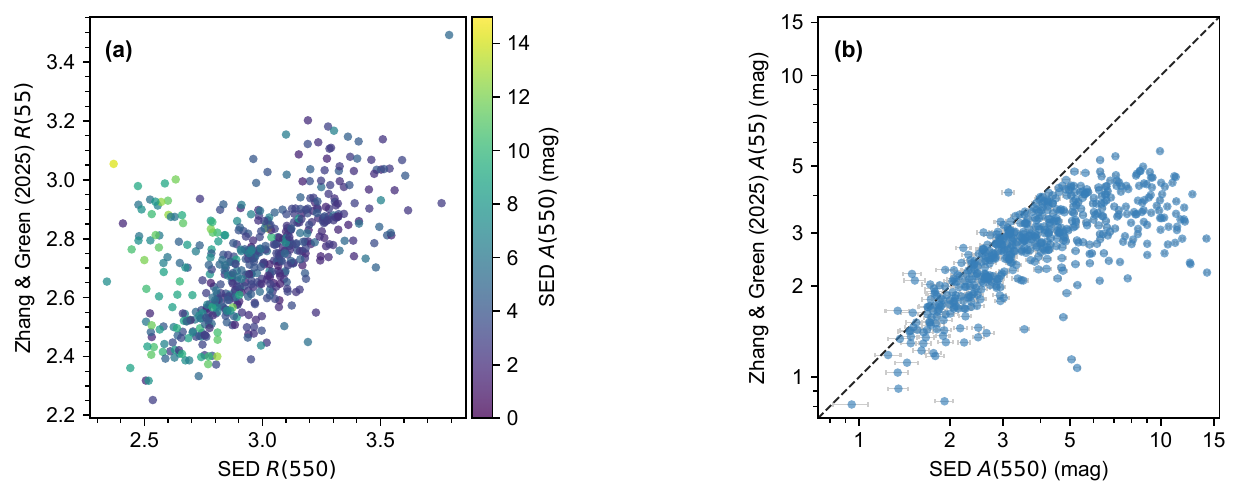}
\caption{Comparison of the inferred \(\afive\) and \(\rfive\) values with the
three-dimensional extinction map of \citet{2025Sci...387.1209Z} for
528 Cepheids with \(\sigma(\rfive)<0.1\). Panel (a) compares
\(\rfive\) with the map \(R(55)\), with points color-coded by
\(\afive\). Panel (b) compares \(\afive\) with the map \(A(55)\); the
black dashed line shows the one-to-one relation.}
\label{fig:r550-zhang2025}
\end{figure*}

Having tested the stellar parameters, extinction, and angular
normalization, we finally examine the primary quantity of interest in
this work, \(\rfive\). We compare our results with the three-dimensional
extinction map of \citet{2025Sci...387.1209Z}, whose \(A(55)\) and \(R(55)\) values are defined in the same way as our
\(\afive\) and \(\rfive\), respectively. The map values are queried at the same PLZ
distances used for the Bayestar19 comparison. We restrict the
comparison to Cepheids with \(\sigma(\rfive)<0.1\) and available map
estimates of \(A(55)\) and \(R(55)\), resulting in 528 objects.
Figure~\ref{fig:r550-zhang2025} presents the comparison: panel (a)
shows \(R(55)\) versus \(\rfive\), with the color scale indicating the
SED-inferred \(\afive\), while panel (b) compares \(A(55)\) with our
inferred \(\afive\).

For the full sample, \(R(55)\) and \(\rfive\) show a positive
correlation, with Pearson \(r=0.583\). The agreement becomes stronger at moderate extinction (\(A_{550}\lesssim 4\) mag). For the 283 Cepheids in this regime, the comparison between \(\afive\) and
\(A(55)\) gives Pearson \(r=0.821\), with a median
\(A_{550}-A(55)=0.304\) mag. The corresponding comparison between
\(\rfive\) and \(R(55)\) gives Pearson \(r=0.735\), with a median
\(\rfive-R(55)=0.313\) and a robust scatter of 0.130. These results
indicate that, at moderate extinction, the two analyses recover similar
trends in \(\rfive\), although their absolute values show a systematic
offset. This offset may reflect differences in the adopted extinction laws,
stellar atmosphere models, and other methodological assumptions.

At higher extinction (\(A_{550}\gtrsim4\) mag), the agreement weakens
substantially. For the remaining 245 Cepheids, the comparison between
\(\afive\) and \(A(55)\) gives a median difference of
\(A_{550}-A(55)=2.508\) mag and Pearson \(r=0.146\). The corresponding
comparison between \(\rfive\) and \(R(55)\) also becomes weaker, with
Pearson \(r=0.451\) and a robust scatter of 0.162 in
\(\rfive-R(55)\). A likely explanation is the limited availability of background stars in
high-extinction regions. When the extinction is strong, distant stars
behind the dust are preferentially removed from the input catalog
because they become too faint to be detected. The extinction map is
therefore mainly constrained by foreground stars and stars located along
lower-extinction paths, which can lead to an underestimate of the total
line-of-sight extinction and weaken the constraints on both \(A(55)\) and
\(R(55)\).

Cepheid-based extinction measurements and field-star extinction maps
therefore provide complementary constraints on Galactic extinction.
Field-star maps offer dense three-dimensional sampling, whereas Cepheids
provide independent probes of more distant and highly obscured sight
lines that are often poorly constrained by field-star samples.

Taken together, these comparisons validate the inferred SED
parameters. The effective temperatures are consistent with independent
spectroscopic and pulsation-based estimates, the inferred extinction
shows good agreement with multiple external determinations, and the
angular normalization is consistent with the SPIPS and G20 results.
Most importantly, the comparison with
\citet{2025Sci...387.1209Z} independently supports the spatial
variations of \(\rfive\) at moderate extinction, although a systematic
offset remains in the absolute \(\rfive\) zero point. With these
validations in place, we use the Cepheid-based \(\rfive\) measurements
in the following section to investigate the large-scale variation of
the extinction curve across the Galactic disk.

\subsection{Large-scale spatial variations in \texorpdfstring{\(\afive\)}{A550} and \texorpdfstring{\(\rfive\)}{R550}}
\label{subsec:r550_distribution}

For the spatial analysis, we use the 1847 Cepheids with
\(\sigma(\rfive)<0.1\). We define a Galactocentric Cartesian coordinate
system with the Galactic center at the origin and the Sun located at
\((X,Y)=(0,8.277)\) kpc \citep{2022AandA...657L..12G}. The Cepheid positions are calculated as
\(X=D\cos b\sin l\) and \(Y=8.277-D\cos b\cos l\), where \(D\) is the
heliocentric distance derived from the PLZ relations, and \(l\) and
\(b\) are the Galactic longitude and latitude adopted from the Cepheid
catalog of \citet{2021AcA....71..205P}.

\begin{figure*}[!t]
\centering
\includegraphics[width=0.9\textwidth]{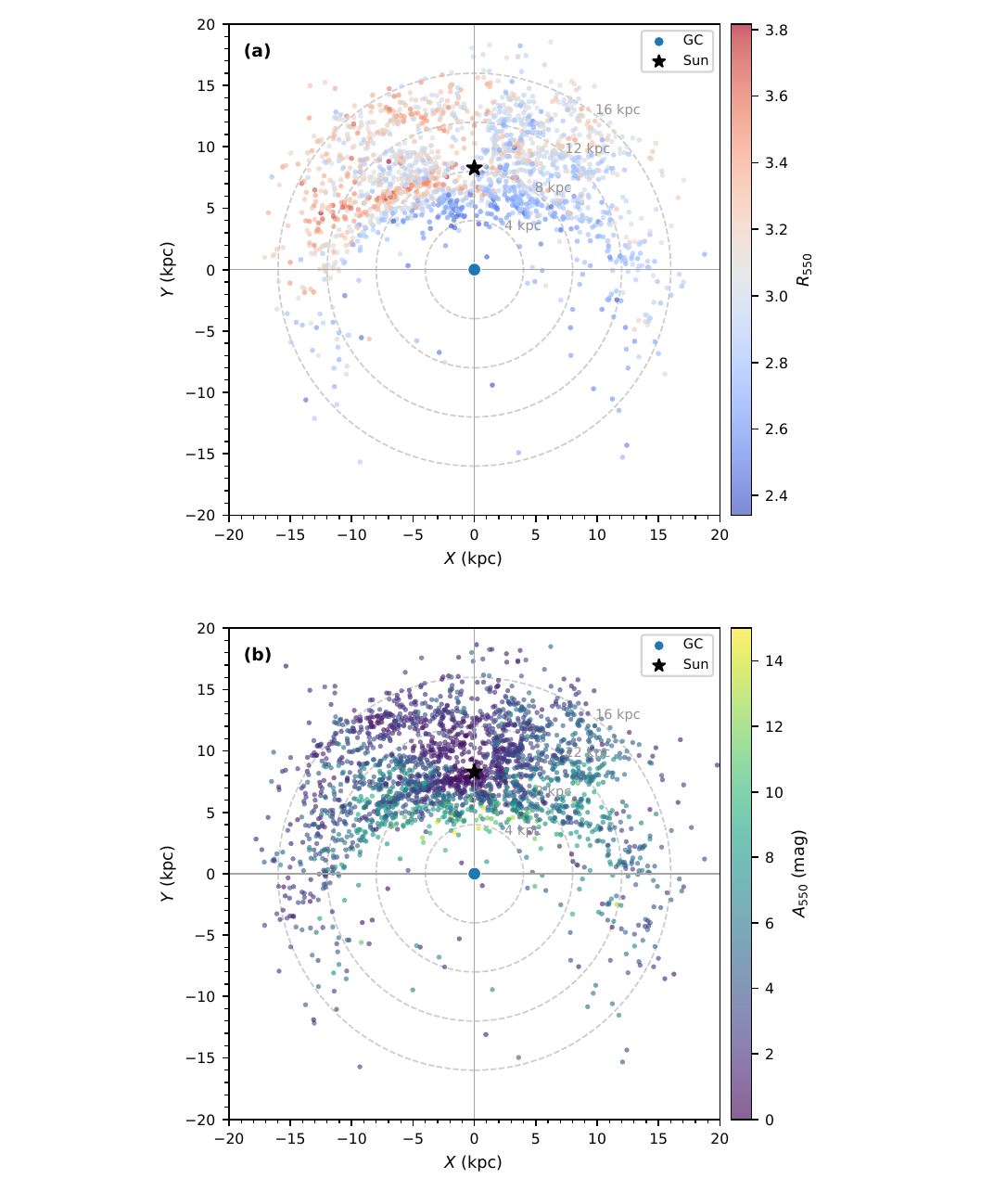}
\caption{Galactocentric \(X\)--\(Y\) distributions of the inferred extinction parameters. Panel (a) shows \(\rfive\) for the 1847 high-precision Cepheids with \(\sigma(\rfive)<0.1\), with the points color-coded by \(\rfive\). Panel (b) shows \(\afive\) for all 2410 Cepheids in the final SED sample, with the points color-coded by \(\afive\). The coordinate system is centered on the Galactic center, and the Sun lies on the positive \(Y\) axis at \((0,8.277)\) kpc \citep{2022AandA...657L..12G}. All Cepheids are shown as circles. Dashed circles mark Galactocentric radii of 4, 8, 12, and 16 kpc.}
\label{fig:r550-xy}
\end{figure*}

Figure~\ref{fig:r550-xy} presents the Galactic-plane distributions of the inferred extinction parameters. Panel (a) shows the spatial variation of \(\rfive\) for the high-precision subset, while panel (b) shows the \(\afive\) distribution for all 2410 Cepheids in the final SED sample. The \(\afive\) map reveals a strongly anisotropic distribution of total extinction toward Galactic Cepheids. Highly extinguished sight lines are concentrated toward the inner Galaxy, whereas substantially lower extinction is found over much of the outer disk. This large-scale anisotropy reflects the highly non-uniform dust columns sampled by Cepheids across the Galactic disk. The \(\rfive\) distribution likewise reveals systematic spatial variations across the sampled disk.

\begin{figure*}[t]
\centering
\includegraphics[width=\textwidth]{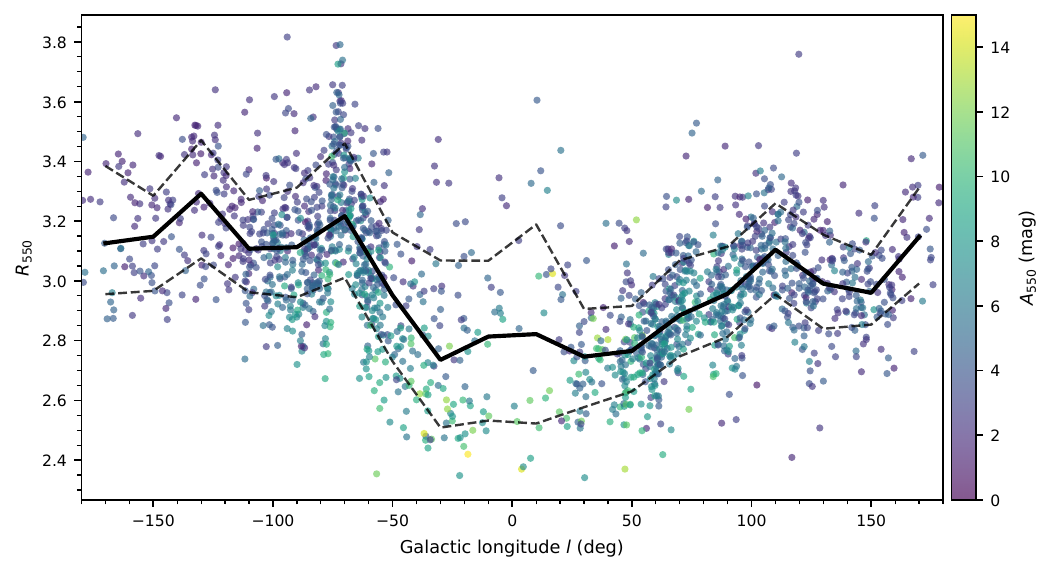}
\caption{\(\rfive\) as a function of Galactic longitude for the 1847 high-precision Cepheids, with the points color-coded by \(\afive\). All Cepheids are shown as circles. The black solid curve and dashed lines show the median and 16th--84th percentiles, respectively, in \(20^\circ\) longitude bins.}
\label{fig:r550-longitude}
\end{figure*}

A clear asymmetry in the median \(\rfive\) values is evident between
the two sides of the sampled disk. Among the Cepheids located at
\(Y>0\), the 871 sources with \(X>0\) show systematically lower
\(\rfive\) values, with a median of 2.948, whereas the 871 sources with
\(X<0\) exhibit systematically higher \(\rfive\) values, with a median
of 3.114. A similar large-scale asymmetry has recently been found from Galactic open clusters, for which \citet{2026AJ....172..241C} reported systematically lower color excess ratios in the first and second Galactic quadrants and higher values in the third and fourth quadrants, qualitatively consistent with the spatial variation in \(R_{550}\) found here. The lower
number of high-precision Cepheids near the Sun is primarily a selection
effect. Nearby Cepheids typically suffer less extinction, which weakens
the wavelength-dependent signatures of the extinction curve in their
SEDs and makes fewer of them satisfy the
\(\sigma(\rfive)<0.1\) selection criterion.

The spatial trends shown in Fig.~\ref{fig:r550-xy} are further
quantified by the longitude distribution in
Fig.~\ref{fig:r550-longitude}. The median values calculated in fixed
\(20^\circ\) longitude bins highlight the large-scale variation of
\(\rfive\), while the substantial scatter among individual sight lines
remains evident. The median \(\rfive\) reaches a local maximum toward the Carina
direction (\(l\simeq-75^\circ\)) compared with the adjacent longitude
bins. This enhancement is consistent with previous reports of
elevated \(\rv\) values toward the Carina star-forming region
\citep{2007ApJ...663..320F,2012AJ....143...41H,2017MNRAS.465.1807M,
2025Sci...387.1209Z,Lallement2026HotStars}.

In contrast, sight lines toward the Galactic center
(\(-20^\circ<l<20^\circ\)) contain 52 high-precision Cepheids with a
median \(\rfive=2.815\). The highly extinguished sight lines in this
region tend to have lower \(\rfive\) values, with many Cepheids showing
\(\rfive\approx2.5\). However, the sparse coverage in this direction
prevents us from determining whether these low values characterize the
Galactic-center direction as a whole. Nevertheless, these lower
\(\rfive\) values are consistent with previous evidence for
steeper-than-standard extinction curves toward the Galactic bulge and
inner Galaxy
\citep[e.g.,][]{2003ApJ...590..284U,2004MNRAS.349..193S,
2008ApJ...680.1174N,2013ApJ...769...88N,2016AandA...593A.124M,
2018ApJ...859..137C,2019ApJ...883...58D}.

\begin{figure}[t]
\centering
\includegraphics[width=\hsize]{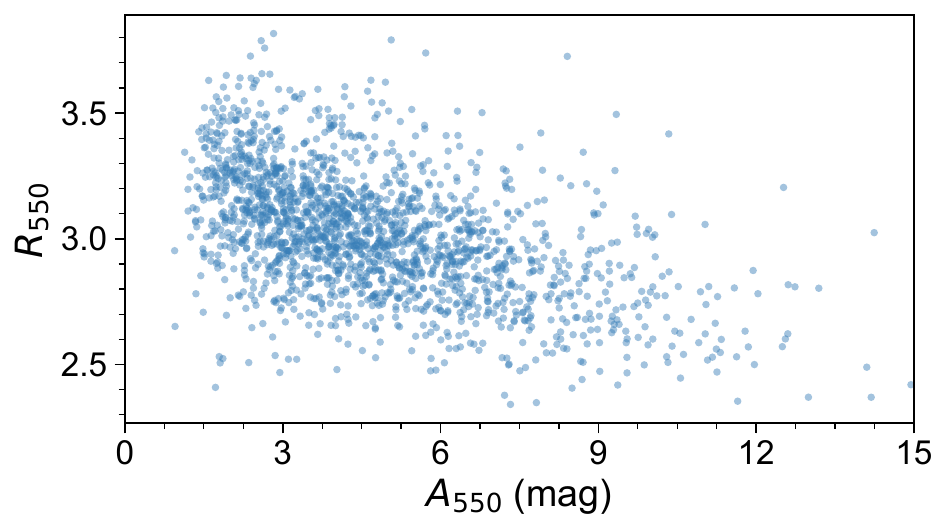}
\caption{Posterior median \(\rfive\) as a function of posterior median \(\afive\) for the 1847 Cepheids with \(\sigma(\rfive)<0.1\).}
\label{fig:r550-vs-a550}
\end{figure}

Figure~\ref{fig:r550-vs-a550} shows the relation between the posterior
median \(\afive\) and \(\rfive\) for the 1847 high-precision Cepheids.
The two parameters exhibit a negative correlation, with an observed
Pearson coefficient of \(r=-0.5038\). After correcting for the
contribution expected from the posterior covariance between \(\afive\)
and \(\rfive\) in the SED inference, the correlation becomes
\(r=-0.5199\). The source-level bootstrap 95\% interval for the corrected
coefficient is \([-0.557,-0.482]\). The persistence of the anticorrelation after this correction indicates
that it is not primarily driven by the parameter covariance in the SED
inference. This result suggests that more highly extinguished sight lines
tend to have lower \(\rfive\) values. The trend is qualitatively
consistent with the anticorrelation between \(R_V\) and
\(E(G_{\rm BP}-G_{\rm RP})\) found for Galactic Cepheids by
\citet{2026ApJ..1001..114W}.

\section{Discussion}
\label{sec:discussion}
\subsection{Interpreting Galactic
\texorpdfstring{\(\rfive\)}{R550} variations}
\label{subsec:r550_interpretation}

The inferred \(\rfive\) characterizes the extinction accumulated
along the entire sight line from the Sun to each Cepheid. When a
sight line passes through multiple interstellar environments, the resulting
extinction curve reflects their combined contributions, with dust
components contributing more strongly to the total \(\afive\) having
a greater influence on the inferred \(\rfive\). The observed spatial variation in \(\rfive\) may therefore arise from changes in the
relative contributions of different interstellar environments along
different sight lines.

One possible interpretation of the observed
\(\rfive\)--\(\afive\) anticorrelation is that more highly extinguished
sight lines contain a larger contribution from translucent molecular
material, as discussed by \citet{2026ApJ..1001..114W}. If such material
tends to have lower \(\rfive\) than the diffuse interstellar medium, as
suggested by several studies
\citep{2018AandA...613A...9M,2023ApJS..269....6Z,
2025Sci...387.1209Z}, its increasing contribution with extinction could
produce the observed trend. However, the connection between extinction
curves and the physical properties of interstellar dust remains
uncertain, and alternative interpretations cannot
be excluded.

Superposed on this overall trend, local variations in the interstellar
environment can introduce additional spatial structure in \(\rfive\).
The enhanced \(\rfive\) toward the Carina direction provides one example.
Higher \(R_V\) values have previously been reported toward the Carina
star-forming region and are often interpreted as
evidence for flatter extinction curves and dust populations with larger
characteristic grain sizes. Grain growth and coagulation in dense
star-forming environments provide a possible mechanism for producing
such dust populations. 

Cepheids are particularly valuable probes of these extinction-curve
variations because they are young, intrinsically luminous, and widely
distributed across the Galactic disk. Their high luminosities allow them to be detected behind dust columns that remove many ordinary field stars from
optical catalogs. Moreover, larger \(\afive\) produces a stronger
wavelength-dependent imprint of extinction on the optical-to-infrared SED,
providing greater leverage on \(\rfive\), as shown by the extinction
dependence of its posterior uncertainty in
Fig.~\ref{fig:param-errors}. Cepheid period--luminosity relations also provide
precise distances, allowing each extinction measurement to be associated
with a sight line ending at a well-determined location.

\subsection{Robustness and model dependence of the inferred
\texorpdfstring{\(\rfive\)}{R550}}
\label{subsec:r550_robustness}

To assess the robustness of the inferred \(\rfive\), we perform
three sets of sensitivity tests involving the empirical PC prior, the priors on \(\logg\) and \(\mh\), and the adopted
extinction law.  The first two tests examine whether the
recovered variations among sight lines in \(\rfive\) depend
strongly on the auxiliary stellar constraints, while the third examines
how the inferred \(\rfive\) values change when a different
extinction law is adopted.

We first assess the sensitivity to the empirical PC prior by repeating
the analysis with either twice the empirical scatter of each PC relation
or no PC prior. As shown in
Fig.~\ref{fig:pc-prior-uncertainty-ratios}, doubling the PC scatters
increases the median posterior uncertainties in \(\teff\), \(\afive\),
and \(\rfive\) by factors of 1.72, 1.72, and 1.10, respectively,
whereas removing the prior increases them by factors of 2.79, 3.00,
and 1.37. Results for the remaining sampled parameters are presented in
Appendix~\ref{appendix:pc-prior-sensitivity}. Despite the reduced
precision, the inferred \(\rfive\) values remain close to the fiducial
results. The paired differences shown in Fig.~\ref{fig:pc-prior-r550-comparison} have robust scatters of
0.0137 when the PC scatters are doubled and 0.0492 when the PC prior
is removed. Thus, weakening the intrinsic-color constraint affects the precision of
\(\teff\) and \(\afive\) much more strongly than that of \(\rfive\).
This result indicates that the empirical PC prior mainly affects the
precision of \(\teff\) and \(\afive\) by constraining the intrinsic SED
and reducing the \(\teff\)--\(\afive\) degeneracy, whereas \(\rfive\) is constrained mainly by the wavelength dependence
of extinction across the optical-to-infrared SED.

We next assess the combined sensitivity to \(\logg\) and \(\mh\) by
fixing \(\logg=2.0\) and \(\mh=0.0\) for all Cepheids and repeating
the inference. Detailed comparisons are presented in
Appendix~\ref{appendix:fixed-atmosphere}. The inferred \(\teff\),
\(\afive\), and \(\log(R/D)\) remain nearly unchanged relative to the
fiducial results, with the close one-to-one agreement in \(\afive\)
shown in Fig.~\ref{fig:fixed-atmosphere-1to1}. The inferred
\(\rfive\) values are similarly stable
(Fig.~\ref{fig:fixed-atmosphere-1to1}), with a robust scatter of
0.0377 in the paired differences. The posterior uncertainties of all
sampled parameters also remain nearly unchanged. These results show
that the inferred \(\rfive\) values are only weakly sensitive to the
adopted assumptions for \(\logg\) and \(\mh\) over the wavelength range
and stellar-parameter regime considered here.

The dominant model dependence of \(\rfive\) arises from the adopted
extinction law. Because many extinction laws are available, we do not attempt an
exhaustive comparison.  Instead, we repeat the full inference using the
extinction laws of \citet[][hereafter WC2019]{2019ApJ...877..116W}
and \citet[][hereafter F19]{2019ApJ...886..108F} as two representative
alternatives to the fiducial G23 model. Detailed results are presented
in Appendix~\ref{appendix:extinction-law}.  The inferred \(\teff\), \(\logg\), \(\mh\), \(\afive\), and
\(\log(R/D)\) remain nearly unchanged, as do their posterior
uncertainties. Figure~\ref{fig:extinction-law-sensitivity} shows the
corresponding comparisons of the extinction parameters. The inferred \(\afive\) values closely follow the one-to-one relation
for both WC2019 and F19, as shown in panels (a) and (c) of
Fig.~\ref{fig:extinction-law-sensitivity}. In contrast, the inferred \(\rfive\) values show systematic differences
from the G23 results in panels (b) and (d). WC2019 generally yields higher \(\rfive\) values,
with a clear slope difference from the one-to-one relation, whereas
F19 yields systematically lower \(\rfive\) values with little evidence
for a comparable slope difference. The systematic difference between WC2019 and G23 likely arises mainly from their different infrared extinction behavior. These comparisons indicate that the relative variations in \(\rfive\)
are more robust than its absolute scale, which depends on the adopted
extinction law. This model dependence
also provides the most likely explanation for the systematic zero-point
difference between our \(\rfive\) values and the \(R(55)\) values of
\citet{2025Sci...387.1209Z} discussed in
Sect.~\ref{subsec:external_validation}.

\subsection{Future prospects}
\label{subsec:future_prospects}

The present framework can be extended with future astrometric,
spectrophotometric, and time-domain data. In the current analysis, the
SED normalization constrains only the \(\log(R/D)\). Incorporating Gaia parallaxes as an additional likelihood
term would allow the stellar radius \(R\) and distance \(D\) to be
constrained separately within the same Bayesian framework. The resulting
radii could be used to calibrate period--radius relations for F and
1O family Cepheids. In addition, the SED-inferred extinction estimates,
combined with Gaia parallaxes, could provide improved extinction
corrections for calibrating optical-to-infrared PLZ relations and for
examining possible Gaia parallax zero-point systematics.

Future spectrophotometric data will provide substantially denser
wavelength sampling than the seven-passband SEDs used here.  Gaia Data Release 4 (DR4)
is expected to provide transit-level BP/RP spectra through the
\texttt{xp\_epoch\_spectrum} product,\footnote{\url{https://www.cosmos.esa.int/web/gaia/dr4}} covering approximately
\(0.33\)--\(1.05\,\mu{\rm m}\), while SPHEREx provides
spectrophotometry over approximately \(0.75\)--\(5\,\mu{\rm m}\)
\citep{2026ApJ...999..139B}.  Combining these data would therefore provide nearly continuous
spectrophotometric coverage over \(0.33\)--\(5\,\mu{\rm m}\),
allowing the intrinsic stellar SED and the wavelength dependence of
extinction to be constrained over a much denser wavelength grid.
Such data should improve the precision of both the stellar and
extinction parameters.
A natural next step is therefore to extend the present forward-modeling
framework to Gaia DR4 BP/RP and SPHEREx spectrophotometry for Galactic Cepheids.

The multi-epoch Gaia DR4 BP/RP and SPHEREx spectrophotometry would
also make it possible to extend the present mean-SED analysis to a
phase-resolved hierarchical framework. In such a model, \(\afive\),
\(\rfive\), distance, and metallicity would be shared across epochs,
while \(\teff\), \(\logg\), and \(R\) would vary with pulsation phase.
The phase-dependent stellar SED could then be modeled explicitly,
rather than approximating each Cepheid by its mean photometric properties. 

A larger Cepheid sample will further improve the spatial mapping of
the Galactic extinction curve.  Gaia DR4 and the Rubin Observatory
Legacy Survey of Space and Time
\citep{2019ApJ...873..111I} are expected to
increase the number of well-characterized Galactic Cepheids and improve
their time-domain information.  In particular, they may extend the
coverage toward the currently undersampled far side of the Galactic
disk and toward more highly extinguished sight lines.  The dense spatial sampling of the Cepheid \(\rfive\) measurements
allows their sight lines to be compared with tracers of the
interstellar medium, providing a way to investigate how the
extinction curve varies among different interstellar environments.

\section{Conclusions}
\label{sec:conclusions}

We developed a Bayesian forward-modeling framework to infer stellar
and extinction parameters from the optical-to-infrared SEDs of Galactic
Cepheids.  Our main conclusions are as follows.

\begin{enumerate}
\item The framework combines stellar-atmosphere spectra, a variable
extinction curve, passband transmission curves, and
Cepheid-specific empirical constraints. In particular, the PC prior constrains the intrinsic colors and alleviates the
\(\teff\)--\(\afive\) degeneracy.  Applying the framework to the
\(G_{\rm BP},G,G_{\rm RP},J,H,K_s,\) and \(W1\) photometry, we infer
the stellar parameters, \(\afive\), \(\rfive\), and \(\log(R/D)\)
for 2410 Galactic Cepheids.

\item The inferred \(\afive\) values span approximately
\(0\)--\(15\) mag.  The precision of \(\rfive\) improves
systematically with increasing \(\afive\), because stronger
extinction produces a more pronounced wavelength-dependent signature
across the SED.  For the 1847 Cepheids with
\(\sigma(\rfive)<0.1\), the \(\rfive\) distribution is approximately
Gaussian, with
\(\rfive=3.012^{+0.247}_{-0.237}\).  Comparisons with external
spectroscopic temperatures, reddening estimates, open-cluster
extinctions, angular diameters, and three-dimensional extinction maps
support the reliability of the inferred stellar and extinction parameters

\item To our knowledge, this work provides the first large-scale
Cepheid-based map of \(\rfive\) across much of the near side of the
Galactic disk.  The inferred \(\rfive\) values show substantial
variations among sight lines together with coherent large-scale
spatial structure. Cepheids on the two sides of the sampled disk show
systematically different \(\rfive\) distributions, with a local
enhancement toward the Carina direction and some of the lowest
\(\rfive\) values found along sight lines toward the Galactic center.
In addition, \(\rfive\) is negatively correlated with \(\afive\), indicating that more highly extinguished sight
lines tend to have lower \(\rfive\) values.

\item Cepheids provide a complementary probe of Galactic
extinction-curve variations because their high luminosities allow them
to be observed along distant and highly obscured sight lines where
ordinary field-star samples become increasingly incomplete. Combined
with their precise distances and broad distribution across the disk,
the inferred \(\rfive\) measurements provide a means of tracing
extinction-curve variations over large Galactic scales and relating
them to the properties of the intervening interstellar medium.
\end{enumerate}

By turning the extinction affecting Cepheids into a probe of the intervening interstellar medium, this work establishes Cepheids as powerful tracers of extinction-curve variations across the Galactic disk.

\begin{acknowledgements}
This work was supported by the National Natural Science Foundation of China (NSFC) through the projects 12322306, 12373028, 12633007, and 12622304. S. W. and X. C. acknowledge support from the Youth Innovation Promotion Association of the CAS (grant Nos. 2023065 and 2022055). RIA is funded by zukunft.niedersachsen, the joint science funding program of the Lower Saxony Ministry of Science and Culture and the Volkswagen Foundation. This work has made use of data from the European Space Agency (ESA) mission
{\it Gaia} (\url{https://www.cosmos.esa.int/gaia}), processed by the {\it Gaia}
Data Processing and Analysis Consortium (DPAC,
\url{https://www.cosmos.esa.int/web/gaia/dpac/consortium}). Funding for the DPAC
has been provided by national institutions, in particular the institutions
participating in the {\it Gaia} Multilateral Agreement. This publication makes use of data products from the Two Micron All Sky Survey, which is a joint project of the University of Massachusetts and the Infrared Processing and Analysis Center/California Institute of Technology, funded by the National Aeronautics and Space Administration and the National Science Foundation. This publication makes use of data products from the Wide-field Infrared Survey Explorer, which is a joint project of the University of California, Los Angeles, and the Jet Propulsion Laboratory/California Institute of Technology, and NEOWISE, which is a project of the Jet Propulsion Laboratory/California Institute of Technology. WISE and NEOWISE are funded by the National Aeronautics and Space Administration. Software used in this work includes Astropy \citep{astropy2013,astropy2018}, NumPy \citep{numpy2020}, SciPy \citep{scipy2020}, Matplotlib \citep{matplotlib2007}, and emcee \citep{emcee2013}.
\end{acknowledgements}

\bibliographystyle{aa}
\bibliography{references}

\begin{thebibliography}{137}
\expandafter\ifx\csname natexlab\endcsname\relax\def\natexlab#1{#1}\fi

\bibitem[{{Ablimit} {et~al.}(2020){Ablimit}, {Zhao}, {Flynn}, \&
  {Bird}}]{Ablimit2020}
{Ablimit}, I., {Zhao}, G., {Flynn}, C., \& {Bird}, S.~A. 2020, \apjl, 895, L12

\bibitem[{{Anders} {et~al.}(2019){Anders}, {Khalatyan}, {Chiappini}, {Queiroz},
  {Santiago}, {Jordi}, {Girardi}, {Brown}, {Matijevi{\v c}}, {Monari},
  {Cantat-Gaudin}, {Weiler}, {Khan}, {Miglio}, {Carrillo}, {Romero-G{\'o}mez},
  {Minchev}, {de Jong}, {Antoja}, {Ramos}, {Steinmetz},
  {et~al.}}]{2019AandA...628A..94A}
{Anders}, F., {Khalatyan}, A., {Chiappini}, C., {et~al.} 2019, \aap, 628, A94

\bibitem[{{Anderson} {et~al.}(2016){Anderson}, {Saio}, {Ekstr{\"o}m}, {Georgy},
  \& {Meynet}}]{2016AandA...591A...8A}
{Anderson}, R.~I., {Saio}, H., {Ekstr{\"o}m}, S., {Georgy}, C., \& {Meynet}, G.
  2016, \aap, 591, A8

\bibitem[{{Andrae} {et~al.}(2023){Andrae}, {Fouesneau}, {Sordo},
  {Bailer-Jones}, {Dharmawardena}, {Rybizki}, {De Angeli}, {Lindstr{\o}m},
  {Marshall}, {Drimmel}, {Korn}, {Soubiran}, {Brouillet}, {Casamiquela}, {Rix},
  {Abreu Aramburu}, {{\'A}lvarez}, {Bakker}, {Bellas-Velidis}, {Bijaoui},
  {Brugaletta}, {Burlacu}, {Carballo}, {Chaoul}, {Chiavassa}, {Contursi},
  {Cooper}, {Creevey}, {Dafonte}, {Dapergolas}, {de Laverny}, {Delchambre},
  {Demouchy}, {Edvardsson}, {Fr{\'e}mat}, {Garabato}, {Garc{\'\i}a-Lario},
  {Garc{\'\i}a-Torres}, {Gavel}, {Gomez}, {Gonz{\'a}lez-Santamar{\'\i}a},
  {Hatzidimitriou}, {Heiter}, {Jean-Antoine Piccolo}, {Kontizas}, {Kordopatis},
  {Lanzafame}, {Lebreton}, {Licata}, {Livanou}, {Lobel}, {Lorca}, {Magdaleno
  Romeo}, {Manteiga}, {Marocco}, {Mary}, {Nicolas}, {Ordenovic}, {Pailler},
  {Palicio}, {Pallas-Quintela}, {Panem}, {Pichon}, {Poggio}, {Recio-Blanco},
  {Riclet}, {Robin}, {Santove{\~n}a}, {Sarro}, {Schultheis}, {Segol},
  {Silvelo}, {Slezak}, {Smart}, {S{\"u}veges}, {Th{\'e}venin}, {Torralba
  Elipe}, {Ulla}, {Utrilla}, {Vallenari}, {van Dillen}, {Zhao}, \&
  {Zorec}}]{2023AandA...674A..27A}
{Andrae}, R., {Fouesneau}, M., {Sordo}, R., {et~al.} 2023, \aap, 674, A27

\bibitem[{{Andrievsky} {et~al.}(2002){Andrievsky}, {Kovtyukh}, {Luck},
  {L{\'e}pine}, {Bersier}, {Maciel}, {Barbuy}, {Klochkova}, {Panchuk}, \&
  {Karpischek}}]{2002A&A...381...32A}
{Andrievsky}, S.~M., {Kovtyukh}, V.~V., {Luck}, R.~E., {et~al.} 2002, \aap,
  381, 32

\bibitem[{{Astropy Collaboration} {et~al.}(2018){Astropy Collaboration},
  {Price-Whelan}, {Sip{\H{o}}cz}, {et~al.}}]{astropy2018}
{Astropy Collaboration}, {Price-Whelan}, A.~M., {Sip{\H{o}}cz}, B.~M., {et~al.}
  2018, AJ, 156, 123

\bibitem[{{Astropy Collaboration} {et~al.}(2013){Astropy Collaboration},
  {Robitaille}, {Tollerud}, {et~al.}}]{astropy2013}
{Astropy Collaboration}, {Robitaille}, T.~P., {Tollerud}, E.~J., {et~al.} 2013,
  A\&A, 558, A33

\bibitem[{{Bailer-Jones}(2011)}]{BailerJones2011}
{Bailer-Jones}, C.~A.~L. 2011, \mnras, 411, 435

\bibitem[{{Bhardwaj} {et~al.}(2014){Bhardwaj}, {Kanbur}, {Singh}, \&
  {Ngeow}}]{2014MNRAS.445.2655B}
{Bhardwaj}, A., {Kanbur}, S.~M., {Singh}, H.~P., \& {Ngeow}, C.-C. 2014,
  \mnras, 445, 2655

\bibitem[{{Bhardwaj} {et~al.}(2016){Bhardwaj}, {Ngeow}, {Kanbur}, \&
  {Singh}}]{2016MNRAS.458.3705B}
{Bhardwaj}, A., {Ngeow}, C.-C., {Kanbur}, S.~M., \& {Singh}, H.~P. 2016,
  \mnras, 458, 3705

\bibitem[{{Bhardwaj} {et~al.}(2024){Bhardwaj}, {Ripepi}, {Testa}, {Molinaro},
  {Marconi}, {De Somma}, {Trentin}, {Musella}, {Storm}, {Sicignano}, \&
  {Catanzaro}}]{2024AandA...683A.234B}
{Bhardwaj}, A., {Ripepi}, V., {Testa}, V., {et~al.} 2024, \aap, 683, A234

\bibitem[{{Blanco}(1956)}]{1956ApJ...123...64B}
{Blanco}, V.~M. 1956, \apj, 123, 64

\bibitem[{{Blanco}(1957)}]{1957ApJ...125..209B}
{Blanco}, V.~M. 1957, \apj, 125, 209

\bibitem[{{Bock} {et~al.}(2026){Bock}, {Aboobaker}, {Adamo}, {Akeson}, {Alred},
  {Alibay}, {Ashby}, {Bach}, {Bleem}, {Bolton}, {Braun}, {Bruton}, {Bryan},
  {Chang}, {Chen}, {Cheng}, {Cheshire}, {Chiang}, {Choppin de Janvry},
  {Condon}, {Cook}, {Cooray}, {Crill}, {Cukierman}, {Dor{\'e}}, {Dowell},
  {Dubois-Felsmann}, {Eifler}, {Everett}, {Fabinsky}, {Faisst}, {Fanson},
  {Farrington}, {Fatahi}, {Fazar}, {Feder}, {Frater}, {Grasshorn Gebhardt},
  {Giri}, {Goldina}, {Gorjian}, {Habib}, {Hart}, {Heinrich}, {Hora}, {Huai},
  {Hui}, {Jo}, {Jeong}, {Kang}, {Kang}, {Kecman}, {Kim}, {Kim}, {Kim}, {Kim},
  {Kim}, {Kirkpatrick}, {Kobayashi}, {Korngut}, {Krause}, {Lee}, {Lee}, {Lee},
  {Lee}, {Lisse}, {Mariani}, {Masters}, {Mauskopf}, {Melnick}, {Minasyan},
  {Mirocha}, {Miyasaka}, {Moore}, {Moore}, {Murgia}, {Naylor}, {Nelson},
  {Nguyen}, {Nguyen}, {Noh}, {Padin}, {Paladini}, {Park}, {Penanen}, {Putnam},
  {Pyo}, {Ramachandra}, {Ramanathan}, {Rustamkulov}, {Reiley}, {Rice}, {Rocca},
  {Seok}, {Smith}, {Stober}, {Susca}, {Teplitz}, {Thelen}, {Tolls}, {Torrini},
  {Trangsrud}, {Unwin}, {Velicheti}, {Wang}, {Wen}, {Werner}, {Williams},
  {Williamson}, {Wincentsen}, {Windhorst}, {Yang}, {Yang}, \&
  {Zemcov}}]{2026ApJ...999..139B}
{Bock}, J.~J., {Aboobaker}, A.~M., {Adamo}, J., {et~al.} 2026, \apj, 999, 139

\bibitem[{{Bohlin}(2014)}]{2014AJ....147..127B}
{Bohlin}, R.~C. 2014, \aj, 147, 127

\bibitem[{{Bono} {et~al.}(2024){Bono}, {Braga}, \&
  {Pietrinferni}}]{2024AandARv..32....4B}
{Bono}, G., {Braga}, V.~F., \& {Pietrinferni}, A. 2024, \aapr, 32, 4

\bibitem[{{Bras} {et~al.}(2025){Bras}, {Kervella}, {M{\'e}rand}, {Afanasiev},
  {Hocd{\'e}}, {Nardetto}, {Gallenne}, {Pietrzy{\'n}ski}, {Bailleul}, \&
  {Kiviaho}}]{2025AandA...698A..97B}
{Bras}, G., {Kervella}, P., {M{\'e}rand}, A., {et~al.} 2025, \aap, 698, A97

\bibitem[{{Bressan} {et~al.}(2012){Bressan}, {Marigo}, {Girardi}, {Salasnich},
  {Dal Cero}, {Rubele}, \& {Nanni}}]{2012MNRAS.427..127B}
{Bressan}, A., {Marigo}, P., {Girardi}, L., {et~al.} 2012, \mnras, 427, 127

\bibitem[{{Cardelli} {et~al.}(1989){Cardelli}, {Clayton}, \&
  {Mathis}}]{cardelli1989}
{Cardelli}, J.~A., {Clayton}, G.~C., \& {Mathis}, J.~S. 1989, ApJ, 345, 245

\bibitem[{{Castelli} \& {Kurucz}(2003)}]{2003IAUS..210P.A20C}
{Castelli}, F. \& {Kurucz}, R.~L. 2003, in IAU Symposium, Vol. 210, Modelling
  of Stellar Atmospheres, ed. N.~{Piskunov}, W.~W. {Weiss}, \& D.~F. {Gray},
  A20

\bibitem[{{Chen} \& {Wang}(2026)}]{2026RAA....26h4003C}
{Chen}, X. \& {Wang}, S. 2026, Research in Astronomy and Astrophysics, 26,
  084003

\bibitem[{{Chen} {et~al.}(2026){Chen}, {Wang}, \& {Chen}}]{2026AJ....172..241C}
{Chen}, X., {Wang}, S., \& {Chen}, X. 2026, \aj, 172, 241

\bibitem[{{Chen} {et~al.}(2018){Chen}, {Wang}, {Deng}, \& {de
  Grijs}}]{2018ApJ...859..137C}
{Chen}, X., {Wang}, S., {Deng}, L., \& {de Grijs}, R. 2018, \apj, 859, 137

\bibitem[{{Chen} {et~al.}(2019){Chen}, {Wang}, {Deng}, {de Grijs}, {Liu}, \&
  {Tian}}]{2019NatAs...3..320C}
{Chen}, X., {Wang}, S., {Deng}, L., {et~al.} 2019, Nature Astronomy, 3, 320

\bibitem[{{Cruz Reyes} \& {Anderson}(2023)}]{2023AandA...672A..85C}
{Cruz Reyes}, M. \& {Anderson}, R.~I. 2023, \aap, 672, A85

\bibitem[{{Cutri} {et~al.}(2013){Cutri}, {Wright}, {Conrow}, {Fowler},
  {Eisenhardt}, {Grillmair}, {Kirkpatrick}, {Masci}, {McCallon}, {Wheelock},
  {Fajardo-Acosta}, {Yan}, {Benford}, {Harbut}, {Jarrett}, {Lake}, {Leisawitz},
  {Ressler}, {Stanford}, {Tsai}, {Liu}, {Helou}, {Mainzer}, {Gettings},
  {Gonzalez}, {Hoffman}, {Marsh}, {Padgett}, {Skrutskie}, {Beck}, {Papin}, \&
  {Wittman}}]{2013wise.rept....1C}
{Cutri}, R.~M., {Wright}, E.~L., {Conrow}, T., {et~al.} 2013, {Explanatory
  Supplement to the AllWISE Data Release Products}, Explanatory Supplement to
  the AllWISE Data Release Products, by R. M. Cutri et al.

\bibitem[{{da Silva} {et~al.}(2023){da Silva}, {D'Orazi}, {Palla}, {Bono},
  {Braga}, {Fabrizio}, {Lemasle}, {Spitoni}, {Matteucci}, {J{\"o}nsson},
  {Kovtyukh}, {Magrini}, {Bergemann}, {Dall'Ora}, {Ferraro}, {Fiorentino},
  {Fran{\c{c}}ois}, {Iannicola}, {Inno}, {Kudritzki}, {Matsunaga}, {Monelli},
  {Nonino}, {Sneden}, {Storm}, {Th{\'e}v{\'e}nin}, {Tsujimoto}, \&
  {Zocchi}}]{2023A&A...678A.195D}
{da Silva}, R., {D'Orazi}, V., {Palla}, M., {et~al.} 2023, \aap, 678, A195

\bibitem[{{Das} {et~al.}(2020){Das}, {Kanbur}, {Bellinger}, {Bhardwaj},
  {Singh}, {Meerdink}, {Proietti}, {Chalmers}, \&
  {Jordan}}]{2020MNRAS.493...29D}
{Das}, S., {Kanbur}, S.~M., {Bellinger}, E.~P., {et~al.} 2020, \mnras, 493, 29

\bibitem[{{De Somma} {et~al.}(2020){De Somma}, {Marconi}, {Molinaro},
  {Cignoni}, {Musella}, \& {Ripepi}}]{2020ApJS..247...30D}
{De Somma}, G., {Marconi}, M., {Molinaro}, R., {et~al.} 2020, \apjs, 247, 30

\bibitem[{{Deka} {et~al.}(2024){Deka}, {Bellinger}, {Kanbur}, {Deb},
  {Bhardwaj}, {Randall}, {Kalici}, \& {Das}}]{2024MNRAS.530.5099D}
{Deka}, M., {Bellinger}, E.~P., {Kanbur}, S.~M., {et~al.} 2024, \mnras, 530,
  5099

\bibitem[{{D{\'e}k{\'a}ny} {et~al.}(2019){D{\'e}k{\'a}ny}, {Hajdu}, {Grebel},
  \& {Catelan}}]{2019ApJ...883...58D}
{D{\'e}k{\'a}ny}, I., {Hajdu}, G., {Grebel}, E.~K., \& {Catelan}, M. 2019,
  \apj, 883, 58

\bibitem[{{Draine}(2003)}]{Draine2003}
{Draine}, B.~T. 2003, ARA\&A, 41, 241

\bibitem[{{Drimmel} {et~al.}(2025){Drimmel}, {Khanna}, {Poggio}, \&
  {Skowron}}]{2025A&A...698A.230D}
{Drimmel}, R., {Khanna}, S., {Poggio}, E., \& {Skowron}, D.~M. 2025, \aap, 698,
  A230

\bibitem[{{Espinoza-Arancibia} {et~al.}(2024){Espinoza-Arancibia}, {Pilecki},
  {Pietrzy{\'n}ski}, {Smolec}, \& {Kervella}}]{2024AandA...682A.185E}
{Espinoza-Arancibia}, F., {Pilecki}, B., {Pietrzy{\'n}ski}, G., {Smolec}, R.,
  \& {Kervella}, P. 2024, \aap, 682, A185

\bibitem[{{Feng} {et~al.}(2026){Feng}, {Huang}, {Zhang}, \& {Liu}}]{Feng2025}
{Feng}, Q., {Huang}, Y., {Zhang}, H., \& {Liu}, J. 2026, \mnras, 546, stag011

\bibitem[{{Fernie} {et~al.}(1995){Fernie}, {Beattie}, {Evans}, \&
  {Seager}}]{1995IBVS.4148....1F}
{Fernie}, J.~D., {Beattie}, B., {Evans}, N.~R., \& {Seager}, S. 1995,
  Information Bulletin on Variable Stars, 4148, 1

\bibitem[{{Fitzpatrick}(1999)}]{fitzpatrick1999}
{Fitzpatrick}, E.~L. 1999, PASP, 111, 63

\bibitem[{{Fitzpatrick} \& {Massa}(2007)}]{2007ApJ...663..320F}
{Fitzpatrick}, E.~L. \& {Massa}, D. 2007, \apj, 663, 320

\bibitem[{{Fitzpatrick} {et~al.}(2019){Fitzpatrick}, {Massa}, {Gordon},
  {Bohlin}, \& {Clayton}}]{2019ApJ...886..108F}
{Fitzpatrick}, E.~L., {Massa}, D., {Gordon}, K.~D., {Bohlin}, R., \& {Clayton},
  G.~C. 2019, \apj, 886, 108

\bibitem[{{Foreman-Mackey} {et~al.}(2013){Foreman-Mackey}, {Hogg}, {Lang}, \&
  {Goodman}}]{emcee2013}
{Foreman-Mackey}, D., {Hogg}, D.~W., {Lang}, D., \& {Goodman}, J. 2013, PASP,
  125, 306

\bibitem[{{Freedman} {et~al.}(2012){Freedman}, {Madore}, {Scowcroft}, {Burns},
  {Monson}, {Persson}, {Seibert}, \& {Rigby}}]{2012ApJ...758...24F}
{Freedman}, W.~L., {Madore}, B.~F., {Scowcroft}, V., {et~al.} 2012, \apj, 758,
  24

\bibitem[{{Gallenne} {et~al.}(2021){Gallenne}, {M{\'e}rand}, {Kervella},
  {Pietrzy{\'n}ski}, {Gieren}, {Hocd{\'e}}, {Breuval}, {Nardetto}, \&
  {Lagadec}}]{2021AandA...651A.113G}
{Gallenne}, A., {M{\'e}rand}, A., {Kervella}, P., {et~al.} 2021, \aap, 651,
  A113

\bibitem[{{Genovali} {et~al.}(2014){Genovali}, {Lemasle}, {Bono}, {Romaniello},
  {Fabrizio}, {Ferraro}, {Iannicola}, {Laney}, {Nonino}, {Bergemann},
  {Buonanno}, {Fran{\c{c}}ois}, {Inno}, {Kudritzki}, {Matsunaga}, {Pedicelli},
  {Primas}, \& {Th{\'e}venin}}]{2014A&A...566A..37G}
{Genovali}, K., {Lemasle}, B., {Bono}, G., {et~al.} 2014, \aap, 566, A37

\bibitem[{{Girardi} {et~al.}(2008){Girardi}, {Dalcanton}, {Williams}, {de
  Jong}, {Gallart}, {Monelli}, {Groenewegen}, {Holtzman}, {Olsen}, {Seth},
  {Weisz}, \& {ANGST/ANGRRR Collaboration}}]{Girardi2008}
{Girardi}, L., {Dalcanton}, J., {Williams}, B., {et~al.} 2008, \pasp, 120, 583

\bibitem[{{Gonz{\'a}lez-Fern{\'a}ndez}
  {et~al.}(2018){Gonz{\'a}lez-Fern{\'a}ndez}, {Hodgkin}, {Irwin},
  {Gonz{\'a}lez-Solares}, {Koposov}, {Lewis}, {Emerson}, {Hewett},
  {Yolda{\textcommabelow s}}, \& {Riello}}]{2018MNRAS.474.5459G}
{Gonz{\'a}lez-Fern{\'a}ndez}, C., {Hodgkin}, S.~T., {Irwin}, M.~J., {et~al.}
  2018, \mnras, 474, 5459

\bibitem[{{Gordon} {et~al.}(2023){Gordon}, {Clayton}, {Decleir}, {Fitzpatrick},
  {Massa}, {Misselt}, \& {Tollerud}}]{2023ApJ...950...86G}
{Gordon}, K.~D., {Clayton}, G.~C., {Decleir}, M., {et~al.} 2023, \apj, 950, 86

\bibitem[{{Gordon} {et~al.}(2003){Gordon}, {Clayton}, {Misselt}, {Landolt}, \&
  {Wolff}}]{Gordon2003}
{Gordon}, K.~D., {Clayton}, G.~C., {Misselt}, K.~A., {Landolt}, A.~U., \&
  {Wolff}, M.~J. 2003, \apj, 594, 279

\bibitem[{{GRAVITY Collaboration}(2022)}]{2022AandA...657L..12G}
{GRAVITY Collaboration}. 2022, \aap, 657, L12

\bibitem[{{Green} {et~al.}(2019){Green}, {Schlafly}, {Zucker}, {Speagle}, \&
  {Finkbeiner}}]{2019ApJ...887...93G}
{Green}, G.~M., {Schlafly}, E., {Zucker}, C., {Speagle}, J.~S., \&
  {Finkbeiner}, D. 2019, \apj, 887, 93

\bibitem[{{Groenewegen}(2018)}]{2018AandA...619A...8G}
{Groenewegen}, M.~A.~T. 2018, \aap, 619, A8

\bibitem[{{Groenewegen}(2020{\natexlab{a}})}]{2020AandA...635A..33G}
{Groenewegen}, M.~A.~T. 2020{\natexlab{a}}, \aap, 635, A33

\bibitem[{{Groenewegen}(2020{\natexlab{b}})}]{2020AandA...640A.113G}
{Groenewegen}, M.~A.~T. 2020{\natexlab{b}}, \aap, 640, A113

\bibitem[{{Groenewegen}(2025)}]{2025AandA...699A.102G}
{Groenewegen}, M.~A.~T. 2025, \aap, 699, A102

\bibitem[{{Groenewegen} \& {Lub}(2023)}]{2023AandA...676A.136G}
{Groenewegen}, M.~A.~T. \& {Lub}, J. 2023, \aap, 676, A136

\bibitem[{{Gustafsson} {et~al.}(2008){Gustafsson}, {Edvardsson}, {Eriksson},
  {J{\o}rgensen}, {Nordlund}, \& {Plez}}]{2008A&A...486..951G}
{Gustafsson}, B., {Edvardsson}, B., {Eriksson}, K., {et~al.} 2008, \aap, 486,
  951

\bibitem[{{H0DN Collaboration} {et~al.}(2026){H0DN Collaboration}, {Casertano},
  {Anand}, {Anderson}, {Beaton}, {Bhardwaj}, {Blakeslee}, {Boubel}, {Breuval},
  {Brout}, {Cantiello}, {Cruz Reyes}, {Cs{\"o}rnyei}, {de Jaeger}, {Dhawan},
  {Di Valentino}, {Galbany}, {Gil-Mar{\'\i}n}, {Graczyk}, {Huang}, {Jensen},
  {Kervella}, {Leibundgut}, {Lengen}, {Li}, {Macri}, {{\"O}z{\"u}lker},
  {Pesce}, {Riess}, {Romaniello}, {Said}, {Sch{\"o}neberg}, {Scolnic},
  {Sicignano}, {Skowron}, {Uddin}, {Verde}, \& {Nota}}]{2026A&A...708A.166H}
{H0DN Collaboration}, {Casertano}, S., {Anand}, G., {et~al.} 2026, \aap, 708,
  A166

\bibitem[{{Harris} {et~al.}(2020){Harris}, {Millman}, {van der Walt},
  {et~al.}}]{numpy2020}
{Harris}, C.~R., {Millman}, K.~J., {van der Walt}, S.~J., {et~al.} 2020,
  Nature, 585, 357

\bibitem[{{Hocd{\'e}} {et~al.}(2020){Hocd{\'e}}, {Nardetto}, {Lagadec},
  {Niccolini}, {Domiciano de Souza}, {M{\'e}rand}, {Kervella}, {Gallenne},
  {Marengo}, {Trahin}, {Gieren}, {Pietrzy{\'n}ski}, {Borgniet}, {Breuval}, \&
  {Javanmardi}}]{2020A&A...633A..47H}
{Hocd{\'e}}, V., {Nardetto}, N., {Lagadec}, E., {et~al.} 2020, \aap, 633, A47

\bibitem[{{Huang} {et~al.}(2024){Huang}, {Feng}, {Khachaturyants}, {Zhang},
  {Liu}, {Shen}, {Beers}, {Lu}, {Wang}, \& {Yuan}}]{Huang2024}
{Huang}, Y., {Feng}, Q., {Khachaturyants}, T., {et~al.} 2024, Nature Astronomy,
  8, 1294

\bibitem[{{Hunt} \& {Reffert}(2024)}]{2024AandA...686A..42H}
{Hunt}, E.~L. \& {Reffert}, S. 2024, \aap, 686, A42

\bibitem[{{Hunter}(2007)}]{matplotlib2007}
{Hunter}, J.~D. 2007, Computing in Science \& Engineering, 9, 90

\bibitem[{{Hur} {et~al.}(2012){Hur}, {Sung}, \&
  {Bessell}}]{2012AJ....143...41H}
{Hur}, H., {Sung}, H., \& {Bessell}, M.~S. 2012, \aj, 143, 41

\bibitem[{{Inno} {et~al.}(2016){Inno}, {Bono}, {Matsunaga}, {Fiorentino},
  {Marconi}, {Lemasle}, {da Silva}, {Soszy{\'n}ski}, {Udalski}, {Romaniello},
  \& {Rix}}]{2016ApJ...832..176I}
{Inno}, L., {Bono}, G., {Matsunaga}, N., {et~al.} 2016, \apj, 832, 176

\bibitem[{{Ivezi{\'c}} {et~al.}(2019)}]{2019ApJ...873..111I}
{Ivezi{\'c}}, {\v Z}. {et~al.} 2019, \apj, 873, 111

\bibitem[{{Kanbur} \& {Ngeow}(2004)}]{2004MNRAS.350..962K}
{Kanbur}, S.~M. \& {Ngeow}, C.-C. 2004, \mnras, 350, 962

\bibitem[{{Kawata} {et~al.}(2019){Kawata}, {Bovy}, {Matsunaga}, \&
  {Baba}}]{Kawata2019}
{Kawata}, D., {Bovy}, J., {Matsunaga}, N., \& {Baba}, J. 2019, \mnras, 482, 40

\bibitem[{{Kiviaho} {et~al.}(2026){Kiviaho}, {Kervella}, {Juvela}, {Gallenne},
  {Nardetto}, {Babusiaux}, {Lallement}, {Hocd{\'e}}, {Bras}, {Evans},
  {M{\'e}rand}, {Pietrzy{\'n}ski}, {Hajdu}, {Netzel}, {Salinas}, {Pilecki},
  {Ga{\l}an}, {Arenou}, {Bailleul}, {Sivkova}, {Gonz{\'a}lez-Vargas},
  {Breuval}, {Rathour}, \& {Apostolova}}]{2026AandA...715A.181K}
{Kiviaho}, W., {Kervella}, P., {Juvela}, M., {et~al.} 2026, \aap, 715, A181

\bibitem[{{Kovtyukh} {et~al.}(2022){Kovtyukh}, {Lemasle}, {Bono}, {Usenko}, {da
  Silva}, {Kniazev}, {Grebel}, {Andronov}, {Shakun}, \&
  {Chinarova}}]{2022MNRAS.510.1894K}
{Kovtyukh}, V., {Lemasle}, B., {Bono}, G., {et~al.} 2022, \mnras, 510, 1894

\bibitem[{{Kurbah} {et~al.}(2025){Kurbah}, {Kanbur}, {Deb}, {Bhardwaj}, {Deka},
  {Das}, \& {Bhuyan}}]{2025MNRAS.541.2594K}
{Kurbah}, K., {Kanbur}, S.~M., {Deb}, S., {et~al.} 2025, \mnras, 541, 2594

\bibitem[{{Lallement} {et~al.}(2026){Lallement}, {Vergely}, \&
  {Cox}}]{Lallement2026HotStars}
{Lallement}, R., {Vergely}, J.~L., \& {Cox}, N.~L.~J. 2026, \aap

\bibitem[{{Lemasle} {et~al.}(2022){Lemasle}, {Lala}, {Kovtyukh}, {Hanke},
  {Prudil}, {Bono}, {Braga}, {da Silva}, {Fabrizio}, {Fiorentino}, {Fran{\c
  c}ois}, {Grebel}, \& {Kniazev}}]{2022AandA...668A..40L}
{Lemasle}, B., {Lala}, H.~N., {Kovtyukh}, V., {et~al.} 2022, \aap, 668, A40

\bibitem[{{Lindegren} {et~al.}(2021){Lindegren}, {Bastian}, {Biermann},
  {Bombrun}, {De Torres}, {Gerlach}, {Geyer}, {Hern{\'a}ndez}, {Hilger},
  {Hobbs}, {Klioner}, {Lammers}, {McMillan}, {Ramos-Lerate},
  {Steidelm{\"u}ller}, {Stephenson}, \& {Van Leeuwen}}]{2021A&A...649A...4L}
{Lindegren}, L., {Bastian}, U., {Biermann}, M., {et~al.} 2021, \aap, 649

\bibitem[{{Liu} {et~al.}(2012){Liu}, {Bailer-Jones}, {Sordo}, {Vallenari},
  {Borrachero}, {Luri}, \& {Sartoretti}}]{2012MNRAS.426.2463L}
{Liu}, C., {Bailer-Jones}, C.~A.~L., {Sordo}, R., {et~al.} 2012, \mnras, 426,
  2463

\bibitem[{{Luck}(2018)}]{2018AJ....156..171L}
{Luck}, R.~E. 2018, \aj, 156, 171

\bibitem[{{Madore}(1982)}]{Madore1982}
{Madore}, B.~F. 1982, \apj, 253, 575

\bibitem[{{Ma{\'\i}z-Apell{\'a}niz}(2004)}]{2004PASP..116..859M}
{Ma{\'\i}z-Apell{\'a}niz}, J. 2004, \pasp, 116, 859

\bibitem[{{Ma{\'i}z Apell{\'a}niz}(2024)}]{2024arXiv240101116M}
{Ma{\'i}z Apell{\'a}niz}, J. 2024, arXiv e-prints, arXiv:2401.01116

\bibitem[{{Ma{\'i}z Apell{\'a}niz} \&
  {Barb{\'a}}(2018)}]{2018AandA...613A...9M}
{Ma{\'i}z Apell{\'a}niz}, J. \& {Barb{\'a}}, R.~H. 2018, \aap, 613, A9

\bibitem[{{Majaess} {et~al.}(2016){Majaess}, {Turner}, {D{\'e}k{\'a}ny},
  {Minniti}, \& {Gieren}}]{2016AandA...593A.124M}
{Majaess}, D., {Turner}, D., {D{\'e}k{\'a}ny}, I., {Minniti}, D., \& {Gieren},
  W. 2016, \aap, 593, A124

\bibitem[{{Matsunaga} {et~al.}(2023){Matsunaga}, {Taniguchi}, {Elgueta},
  {Tsujimoto}, {Baba}, {McWilliam}, {Otsubo}, {Sarugaku}, {Takeuchi}, {Katoh},
  {Hamano}, {Ikeda}, {Kawakita}, {Hull}, {Albarrac{\'\i}n}, {Bono}, \&
  {D'Orazi}}]{2023ApJ...954..198M}
{Matsunaga}, N., {Taniguchi}, D., {Elgueta}, S.~S., {et~al.} 2023, \apj, 954,
  198

\bibitem[{{M{\'e}rand} {et~al.}(2015){M{\'e}rand}, {Kervella}, {Breitfelder},
  {Gallenne}, {Coud{\'e} du Foresto}, {ten Brummelaar}, {McAlister}, {Ridgway},
  {Sturmann}, {Sturmann}, \& {Turner}}]{2015AandA...584A..80M}
{M{\'e}rand}, A., {Kervella}, P., {Breitfelder}, J., {et~al.} 2015, \aap, 584,
  A80

\bibitem[{{M{\'e}sz{\'a}ros} {et~al.}(2024){M{\'e}sz{\'a}ros}, {Bohlin},
  {Allende Prieto}, {Cseh}, {Kov{\'a}cs}, {Fleming}, {Dencs}, {Deustua},
  {Gordon}, {Hubeny}, {Mez{\H{o}}}, \& {Truszek}}]{2024AandA...688A.197M}
{M{\'e}sz{\'a}ros}, S., {Bohlin}, R., {Allende Prieto}, C., {et~al.} 2024,
  \aap, 688, A197

\bibitem[{{Minniti} {et~al.}(2021){Minniti}, {Zoccali}, {Rojas-Arriagada},
  {Minniti}, {Sbordone}, {Contreras Ramos}, {Braga}, {Catelan}, {Duffau},
  {Gieren}, {Marconi}, \& {Valcarce}}]{2021A&A...654A.138M}
{Minniti}, J.~H., {Zoccali}, M., {Rojas-Arriagada}, A., {et~al.} 2021, \aap,
  654, A138

\bibitem[{{Mohr-Smith} {et~al.}(2017){Mohr-Smith}, {Drew}, {Napiwotzki},
  {Sim{\'o}n-D{\'i}az}, {Wright}, {Barentsen}, {Eisl{\"o}ffel}, {Farnhill},
  {Greimel}, {Mongui{\'o}}, {Kalari}, {Parker}, \&
  {Vink}}]{2017MNRAS.465.1807M}
{Mohr-Smith}, M., {Drew}, J.~E., {Napiwotzki}, R., {et~al.} 2017, \mnras, 465,
  1807

\bibitem[{{Monson} \& {Pierce}(2011)}]{2011ApJS..193...12M}
{Monson}, A.~J. \& {Pierce}, M.~J. 2011, \apjs, 193, 12

\bibitem[{{Mr{\'o}z} {et~al.}(2019){Mr{\'o}z}, {Udalski}, {Skowron}, {Skowron},
  {Soszy{\'n}ski}, {Pietrukowicz}, {Szyma{\'n}ski}, {Poleski}, {Koz{\l}owski},
  \& {Ulaczyk}}]{2019ApJ...870L..10M}
{Mr{\'o}z}, P., {Udalski}, A., {Skowron}, D.~M., {et~al.} 2019, \apjl, 870, L10

\bibitem[{{Mucciarelli} {et~al.}(2021){Mucciarelli}, {Bellazzini}, \&
  {Massari}}]{2021AandA...653A..90M}
{Mucciarelli}, A., {Bellazzini}, M., \& {Massari}, D. 2021, \aap, 653, A90

\bibitem[{{Nataf} {et~al.}(2013){Nataf}, {Gould}, {Fouqu{\'e}}, {Gonzalez},
  {Johnson}, {Skowron}, {Udalski}, {Szyma{\'n}ski}, {Kubiak},
  {Pietrzy{\'n}ski}, {Soszy{\'n}ski}, {Ulaczyk}, {Wyrzykowski}, \&
  {Poleski}}]{2013ApJ...769...88N}
{Nataf}, D.~M., {Gould}, A., {Fouqu{\'e}}, P., {et~al.} 2013, \apj, 769, 88

\bibitem[{{Nishiyama} {et~al.}(2008){Nishiyama}, {Nagata}, {Tamura}, {Kandori},
  {Hatano}, {Sato}, \& {Sugitani}}]{2008ApJ...680.1174N}
{Nishiyama}, S., {Nagata}, T., {Tamura}, M., {et~al.} 2008, \apj, 680, 1174

\bibitem[{{Nunnari} {et~al.}(2026){Nunnari}, {D'Orazi}, {Fiorentino}, {Braga},
  {Bono}, {Fabrizio}, {J{\"o}nsson}, {Kudritzki}, {da Silva}, {Bergemann},
  {Poggio}, {Otto}, {Baeza-Villagra}, {Bragaglia}, {Ceci}, {Dall'Ora}, {Inno},
  {Lardo}, {Matsunaga}, {Monelli}, {S{\'a}nchez-Benavente}, {Sneden},
  {Tantalo}, {Th{\'e}v{\'e}nin}, {Kovtyukh}, {Di Criscienzo}, \& {B{\"o}cek
  Topcu}}]{2026AandA...708A..17N}
{Nunnari}, A., {D'Orazi}, V., {Fiorentino}, G., {et~al.} 2026, \aap, 708, A17

\bibitem[{{Onken} {et~al.}(2024){Onken}, {Wolf}, {Bessell}, {Chang}, {Luvaul},
  {Tonry}, {White}, \& {Da Costa}}]{2024PASA...41...61O}
{Onken}, C.~A., {Wolf}, C., {Bessell}, M.~S., {et~al.} 2024, PASA, 41, e061

\bibitem[{{Pejcha} \& {Kochanek}(2012)}]{2012ApJ...748..107P}
{Pejcha}, O. \& {Kochanek}, C.~S. 2012, \apj, 748, 107

\bibitem[{{Pietrukowicz} {et~al.}(2021){Pietrukowicz}, {Soszy{\'n}ski}, \&
  {Udalski}}]{2021AcA....71..205P}
{Pietrukowicz}, P., {Soszy{\'n}ski}, I., \& {Udalski}, A. 2021, \actaa, 71, 205

\bibitem[{{Pilecki}(2024)}]{2024ApJ...970L..14P}
{Pilecki}, B. 2024, \apjl, 970, L14

\bibitem[{{Queiroz} {et~al.}(2018){Queiroz}, {Anders}, {Santiago}, {Chiappini},
  {Steinmetz}, {Dal Ponte}, {Stassun}, {da Costa}, {Maia}, {Crestani}, {Beers},
  {Fern{\'a}ndez-Trincado}, {Garc{\'i}a-Hern{\'a}ndez}, {Roman-Lopes}, \&
  {Zamora}}]{2018MNRAS.476.2556Q}
{Queiroz}, A.~B.~A., {Anders}, F., {Santiago}, B.~X., {et~al.} 2018, \mnras,
  476, 2556

\bibitem[{{Riello} {et~al.}(2021){Riello}, {De Angeli}, {Evans}, {Montegriffo},
  {Carrasco}, {Busso}, {Palaversa}, {Burgess}, {Diener}, {Davidson}, {Rowell},
  {Fabricius}, {Jordi}, {Bellazzini}, {Pancino}, {Harrison}, {Cacciari}, {van
  Leeuwen}, {Hambly}, {Hodgkin}, {Osborne}, {Altavilla}, {Barstow}, {Brown},
  {Castellani}, {Cowell}, {De Luise}, {Gilmore}, {Giuffrida}, {Hidalgo},
  {Holland}, {Marinoni}, {Pagani}, {Piersimoni}, {Pulone}, {Ragaini}, {Rainer},
  {Richards}, {Sanna}, {Walton}, {Weiler}, \& {Yoldas}}]{2021AandA...649A...3R}
{Riello}, M., {De Angeli}, F., {Evans}, D.~W., {et~al.} 2021, \aap, 649, A3

\bibitem[{{Riess} {et~al.}(2022){Riess}, {Yuan}, {Macri}, {Scolnic}, {Brout},
  {Casertano}, {Jones}, {Murakami}, {Anand}, {Breuval}, {Brink}, {Filippenko},
  {Hoffmann}, {Jha}, {D'Arcy Kenworthy}, {Mackenty}, {Stahl}, \&
  {Zheng}}]{Riess2022}
{Riess}, A.~G., {Yuan}, W., {Macri}, L.~M., {et~al.} 2022, \apjl, 934, L7

\bibitem[{{Ripepi} {et~al.}(2021){Ripepi}, {Catanzaro}, {Molinaro}, {Gatto},
  {De Somma}, {Marconi}, {Romaniello}, {Leccia}, {Musella}, {Trentin},
  {Clementini}, {Testa}, {Cusano}, \& {Storm}}]{2021MNRAS.508.4047R}
{Ripepi}, V., {Catanzaro}, G., {Molinaro}, R., {et~al.} 2021, \mnras, 508, 4047

\bibitem[{{Ripepi} {et~al.}(2022){Ripepi}, {Chemin}, {Molinaro}, {Cioni},
  {Bekki}, {Clementini}, {de Grijs}, {De Somma}, {El Youssoufi}, {Girardi},
  {Groenewegen}, {Ivanov}, {Marconi}, {McMillan}, \& {van
  Loon}}]{2022MNRAS.512..563R}
{Ripepi}, V., {Chemin}, L., {Molinaro}, R., {et~al.} 2022, \mnras, 512, 563

\bibitem[{{Ripepi} {et~al.}(2023){Ripepi}, {Clementini}, {Molinaro}, {Leccia},
  {Plachy}, {Moln{\'a}r}, {Rimoldini}, {Musella}, {Marconi}, {Garofalo},
  {Audard}, {Holl}, {Evans}, {Jevardat de Fombelle}, {Lecoeur-Taibi},
  {Marchal}, {Mowlavi}, {Muraveva}, {Nienartowicz}, {Sartoretti}, {Szabados},
  \& {Eyer}}]{2023gaia_ceph}
{Ripepi}, V., {Clementini}, G., {Molinaro}, R., {et~al.} 2023, \aap, 674, A17

\bibitem[{{Rodrigo} {et~al.}(2024){Rodrigo}, {Cruz}, {Aguilar}, {Aller},
  {Solano}, {G{\'a}lvez-Ortiz}, {Jim{\'e}nez-Esteban}, {Mas-Buitrago}, {Bayo},
  {Cort{\'e}s-Contreras}, {Murillo-Ojeda}, {Bonoli}, {Cenarro}, {Dupke},
  {L{\'o}pez-Sanjuan}, {Mar{\'i}n-Franch}, {Mendes de Oliveira}, {Moles},
  {Taylor}, {Varela}, \& {V{\'a}zquez Ramio}}]{2024AandA...689A..93R}
{Rodrigo}, C., {Cruz}, P., {Aguilar}, J.~F., {et~al.} 2024, \aap, 689, A93

\bibitem[{{Romaniello} {et~al.}(2002){Romaniello}, {Panagia}, {Scuderi}, \&
  {Kirshner}}]{2002AJ....123..915R}
{Romaniello}, M., {Panagia}, N., {Scuderi}, S., \& {Kirshner}, R.~P. 2002, \aj,
  123, 915

\bibitem[{{Schlafly} {et~al.}(2019){Schlafly}, {Meisner}, \&
  {Green}}]{2019ApJS..240...30S}
{Schlafly}, E.~F., {Meisner}, A.~M., \& {Green}, G.~M. 2019, \apjs, 240, 30

\bibitem[{{Schlafly} {et~al.}(2016){Schlafly}, {Meisner}, {Stutz},
  {Kainulainen}, {Peek}, {Tchernyshyov}, {Rix}, {Finkbeiner}, {Covey}, {Green},
  {Bell}, {Burgett}, {Chambers}, {Draper}, {Flewelling}, {Hodapp}, {Kaiser},
  {Magnier}, {Martin}, {Metcalfe}, {Wainscoat}, \& {Waters}}]{Schlafly2016}
{Schlafly}, E.~F., {Meisner}, A.~M., {Stutz}, A.~M., {et~al.} 2016, \apj, 821,
  78

\bibitem[{{Semczuk} {et~al.}(2023){Semczuk}, {Dehnen}, {Sch{\"o}nrich}, \&
  {Athanassoula}}]{Semczuk2023}
{Semczuk}, M., {Dehnen}, W., {Sch{\"o}nrich}, R., \& {Athanassoula}, E. 2023,
  \mnras, 519, 902

\bibitem[{{Skowron} {et~al.}(2025){Skowron}, {Drimmel}, {Khanna}, {Spagna},
  {Poggio}, \& {Ramos}}]{2025ApJS..278...57S}
{Skowron}, D.~M., {Drimmel}, R., {Khanna}, S., {et~al.} 2025, \apjs, 278, 57

\bibitem[{{Skowron} {et~al.}(2026){Skowron}, {Fouesneau}, {Drimmel}, \&
  {Khanna}}]{2026ApJ...998L...9S}
{Skowron}, D.~M., {Fouesneau}, M., {Drimmel}, R., \& {Khanna}, S. 2026, \apjl,
  998, L9

\bibitem[{{Skowron} {et~al.}(2019){Skowron}, {Skowron}, {Mr{\'o}z}, {Udalski},
  {Pietrukowicz}, {Soszy{\'n}ski}, {Szyma{\'n}ski}, {Poleski}, {Koz{\l}owski},
  {Ulaczyk}, {Rybicki}, \& {Iwanek}}]{2019Sci...365..478S}
{Skowron}, D.~M., {Skowron}, J., {Mr{\'o}z}, P., {et~al.} 2019, Science, 365,
  478

\bibitem[{{Skowron} {et~al.}(2021){Skowron}, {Skowron}, {Udalski},
  {Szyma{\'n}ski}, {Soszy{\'n}ski}, {Wyrzykowski}, {Ulaczyk}, {Poleski},
  {Koz{\l}owski}, {Pietrukowicz}, {Mr{\'o}z}, {Rybicki}, {Iwanek}, {Wrona}, \&
  {Gromadzki}}]{2021ApJS..252...23S}
{Skowron}, D.~M., {Skowron}, J., {Udalski}, A., {et~al.} 2021, \apjs, 252, 23

\bibitem[{{Skrutskie} {et~al.}(2006){Skrutskie}, {Cutri}, {Stiening},
  {et~al.}}]{skrutskie2006}
{Skrutskie}, M.~F., {Cutri}, R.~M., {Stiening}, R., {et~al.} 2006, AJ, 131,
  1163

\bibitem[{{Smolec} {et~al.}(2026){Smolec}, {Zi{\'o}{\l}kowska}, {Rathour},
  {Hocd{\'e}}, \& {Wielg{\'o}rski}}]{2026ApJS..284...60S}
{Smolec}, R., {Zi{\'o}{\l}kowska}, O., {Rathour}, R.~S., {Hocd{\'e}}, V., \&
  {Wielg{\'o}rski}, P. 2026, \apjs, 284, 60

\bibitem[{{Soszy{\'n}ski} {et~al.}(2005){Soszy{\'n}ski}, {Gieren}, \&
  {Pietrzy{\'n}ski}}]{2005PASP..117..823S}
{Soszy{\'n}ski}, I., {Gieren}, W., \& {Pietrzy{\'n}ski}, G. 2005, \pasp, 117,
  823

\bibitem[{{Soszy{\'n}ski} {et~al.}(2019){Soszy{\'n}ski}, {Udalski},
  {Szyma{\'n}ski}, {Pietrukowicz}, {Skowron}, {Skowron}, {Poleski},
  {Koz{\l}owski}, {Mr{\'o}z}, {Ulaczyk}, {Rybicki}, {Iwanek}, \&
  {Wrona}}]{2019AcA....69...87S}
{Soszy{\'n}ski}, I., {Udalski}, A., {Szyma{\'n}ski}, M.~K., {et~al.} 2019,
  \actaa, 69, 87

\bibitem[{{Soszy{\'n}ski} {et~al.}(2015){Soszy{\'n}ski}, {Udalski},
  {Szyma{\'n}ski}, {Skowron}, {Pietrzy{\'n}ski}, {Poleski}, {Pietrukowicz},
  {Skowron}, {Mr{\'o}z}, {Koz{\l}owski}, {Wyrzykowski}, {Ulaczyk}, \&
  {Pawlak}}]{2015AcA....65..297S}
{Soszy{\'n}ski}, I., {Udalski}, A., {Szyma{\'n}ski}, M.~K., {et~al.} 2015,
  \actaa, 65, 297

\bibitem[{{Soszy{\'n}ski} {et~al.}(2017){Soszy{\'n}ski}, {Udalski},
  {Szyma{\'n}ski}, {Wyrzykowski}, {Ulaczyk}, {Poleski}, {Pietrukowicz},
  {Koz{\l}owski}, {Skowron}, {Skowron}, {Mr{\'o}z}, \&
  {Pawlak}}]{2017AcA....67..103S}
{Soszy{\'n}ski}, I., {Udalski}, A., {Szyma{\'n}ski}, M.~K., {et~al.} 2017,
  \actaa, 67, 103

\bibitem[{{Speagle} {et~al.}(2025){Speagle}, {Zucker}, {Beane}, {Cargile},
  {Dotter}, {Finkbeiner}, {Green}, {Johnson}, {Schlafly}, {Bonaca}, {Conroy},
  {Eadie}, {Eisenstein}, {Goodman}, {Han}, {Kamdar}, {Naidu}, {Rix},
  {Saydjari}, {Ting}, \& {Zelko}}]{2025arXiv250302227S}
{Speagle}, J.~S., {Zucker}, C., {Beane}, A., {et~al.} 2025, arXiv e-prints,
  arXiv:2503.02227

\bibitem[{{Storm} {et~al.}(2011){Storm}, {Gieren}, {Fouqu{\'e}}, {Barnes},
  {Pietrzy{\'n}ski}, {Nardetto}, {Weber}, {Granzer}, \&
  {Strassmeier}}]{2011A&A...534A..94S}
{Storm}, J., {Gieren}, W., {Fouqu{\'e}}, P., {et~al.} 2011, \aap, 534, A94

\bibitem[{{Sumi}(2004)}]{2004MNRAS.349..193S}
{Sumi}, T. 2004, \mnras, 349, 193

\bibitem[{{Tammann} {et~al.}(2003){Tammann}, {Sandage}, \&
  {Reindl}}]{2003AandA...404..423T}
{Tammann}, G.~A., {Sandage}, A., \& {Reindl}, B. 2003, \aap, 404, 423

\bibitem[{{Trahin} {et~al.}(2021){Trahin}, {Breuval}, {Kervella}, {M{\'e}rand},
  {Nardetto}, {Gallenne}, {Hocd{\'e}}, \& {Gieren}}]{2021AandA...656A.102T}
{Trahin}, B., {Breuval}, L., {Kervella}, P., {et~al.} 2021, \aap, 656, A102

\bibitem[{{Trentin} {et~al.}(2024){Trentin}, {Catanzaro}, {Ripepi},
  {Alonso-Santiago}, {Molinaro}, {Storm}, {De Somma}, {Marconi}, {Bhardwaj},
  {Gatto}, {Musella}, \& {Testa}}]{2024AandA...690A.246T}
{Trentin}, E., {Catanzaro}, G., {Ripepi}, V., {et~al.} 2024, \aap, 690, A246

\bibitem[{{Trentin} {et~al.}(2026){Trentin}, {Catanzaro}, {Ripepi}, {Luongo},
  {Marconi}, {Musella}, {Cusano}, {Storm}, {Bhardwaj}, {De Somma}, {Leccia},
  {Sicignano}, {Molinaro}, \& {Testa}}]{2026AandA...707A.142T}
{Trentin}, E., {Catanzaro}, G., {Ripepi}, V., {et~al.} 2026, \aap, 707, A142

\bibitem[{{Udalski}(2003)}]{2003ApJ...590..284U}
{Udalski}, A. 2003, \apj, 590, 284

\bibitem[{{van Leeuwen} {et~al.}(2007){van Leeuwen}, {Feast}, {Whitelock}, \&
  {Laney}}]{2007MNRAS.379..723V}
{van Leeuwen}, F., {Feast}, M.~W., {Whitelock}, P.~A., \& {Laney}, C.~D. 2007,
  \mnras, 379, 723

\bibitem[{{Vines} \& {Jenkins}(2022)}]{2022MNRAS.513.2719V}
{Vines}, J.~I. \& {Jenkins}, J.~S. 2022, \mnras, 513, 2719

\bibitem[{{Virtanen} {et~al.}(2020){Virtanen}, {Gommers}, {Oliphant},
  {et~al.}}]{scipy2020}
{Virtanen}, P., {Gommers}, R., {Oliphant}, T.~E., {et~al.} 2020, Nature
  Methods, 17, 261

\bibitem[{{Wang} \& {Chen}(2025)}]{2025ApJ...981..179W}
{Wang}, H. \& {Chen}, X. 2025, \apj, 981, 179

\bibitem[{{Wang} {et~al.}(2026){Wang}, {Chen}, \& {Wang}}]{2026ApJ..1001..114W}
{Wang}, H., {Chen}, X., \& {Wang}, S. 2026, \apj, 1001, 114

\bibitem[{{Wang} {et~al.}(2024){Wang}, {Xu}, {Lin}, {Hao}, {Liu}, \&
  {Li}}]{2024AJ....168...34W}
{Wang}, H., {Xu}, Y., {Lin}, Z., {et~al.} 2024, \aj, 168, 34

\bibitem[{{Wang} \& {Chen}(2019)}]{2019ApJ...877..116W}
{Wang}, S. \& {Chen}, X. 2019, \apj, 877, 116

\bibitem[{{Wang} \& {Chen}(2023)}]{2023ApJ...946...43W}
{Wang}, S. \& {Chen}, X. 2023, \apj, 946, 43

\bibitem[{{Wang} {et~al.}(2018){Wang}, {Chen}, {de Grijs}, \&
  {Deng}}]{2018ApJ...852...78W}
{Wang}, S., {Chen}, X., {de Grijs}, R., \& {Deng}, L. 2018, \apj, 852, 78

\bibitem[{{Wright} {et~al.}(2010){Wright}, {Eisenhardt}, {Mainzer},
  {et~al.}}]{wright2010}
{Wright}, E.~L., {Eisenhardt}, P.~R.~M., {Mainzer}, A.~K., {et~al.} 2010, AJ,
  140, 1868

\bibitem[{{Zhang} \& {Yuan}(2023)}]{2023ApJS..264...14Z}
{Zhang}, R. \& {Yuan}, H. 2023, \apjs, 264, 14

\bibitem[{{Zhang} {et~al.}(2023){Zhang}, {Yuan}, \&
  {Chen}}]{2023ApJS..269....6Z}
{Zhang}, R., {Yuan}, H., \& {Chen}, B. 2023, \apjs, 269, 6

\bibitem[{{Zhang} \& {Green}(2025)}]{2025Sci...387.1209Z}
{Zhang}, X. \& {Green}, G.~M. 2025, Science, 387, 1209

\bibitem[{{Zhou} {et~al.}(2025){Zhou}, {Chen}, {Deng}, {Wang}, {Wang}, \&
  {Zhang}}]{2025ApJ...989..213Z}
{Zhou}, X., {Chen}, X., {Deng}, L., {et~al.} 2025, \apj, 989, 213

\end{thebibliography}

\begin{appendix}
\raggedbottom
\section{Distributions of the inferred stellar parameters and
\(\log(R/D)\)}
\label{appendix:parameter-distributions}

\begin{figure}[t]
\centering
\includegraphics[width=\columnwidth]{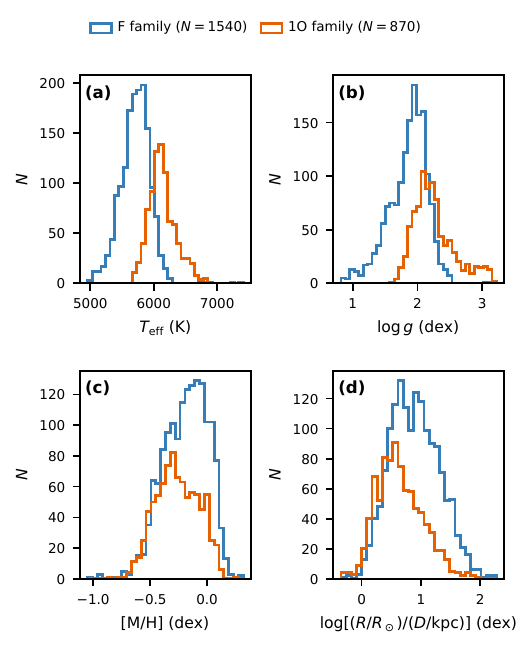}
\caption{Count distributions of the posterior median
(a) \(\teff\), (b) \(\logg\), (c) \(\mh\), and (d) \(\log(R/D)\) for the F family (blue) and the 1O family (orange).  The total family sample sizes are given in the legend.}
\label{fig:stellar-parameter-distributions}
\end{figure}

Figure~\ref{fig:stellar-parameter-distributions} shows the distributions
of the posterior medians of \(\teff\), \(\logg\), \(\mh\), and
\(\log(R/D)\) for the F and 1O families defined in
Sect.~\ref{subsec:lmc_pc}. The 1O family is systematically hotter and
has higher \(\logg\) than the F family, with median \(\teff\) values of
6112 and 5728 K and median \(\logg\) values of 2.196 and 1.913 dex,
respectively. These differences are consistent with the typical
locations of F and 1O family Cepheids within the instability strip,
with 1O Cepheids preferentially occupying the hotter, higher-gravity
region. By contrast, the inferred \(\mh\) distributions overlap
substantially, with median values of \(-0.170\) and \(-0.270\) dex for
the F and 1O families, respectively. The \(\log(R/D)\) distributions
are also broad and overlapping, with corresponding median values of
0.881 and 0.603 dex. Because \(\logg\) and \(\mh\) are strongly
informed by the auxiliary priors adopted in the SED inference, their
distributions should not be interpreted as independent measurements of
the underlying properties of the Galactic Cepheid populations.

\section{Sensitivity to the PC prior}
\label{appendix:pc-prior-sensitivity}

\begin{figure}[]
    \centering
    \includegraphics[width=\columnwidth]{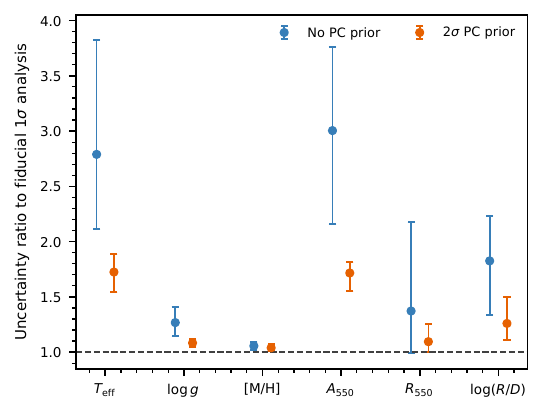}
    \caption{Ratios of posterior uncertainties obtained without a PC prior (blue circles) and with a \(2\sigma\) PC prior (orange circles) to those from the fiducial \(1\sigma\) analysis for the six sampled parameters. Points and error bars show the median and 16th--84th percentile range over the corresponding matched samples.}
    \label{fig:pc-prior-uncertainty-ratios}
\end{figure}

\begin{figure*}[t]
    \centering
    \includegraphics[width=0.80\textwidth]{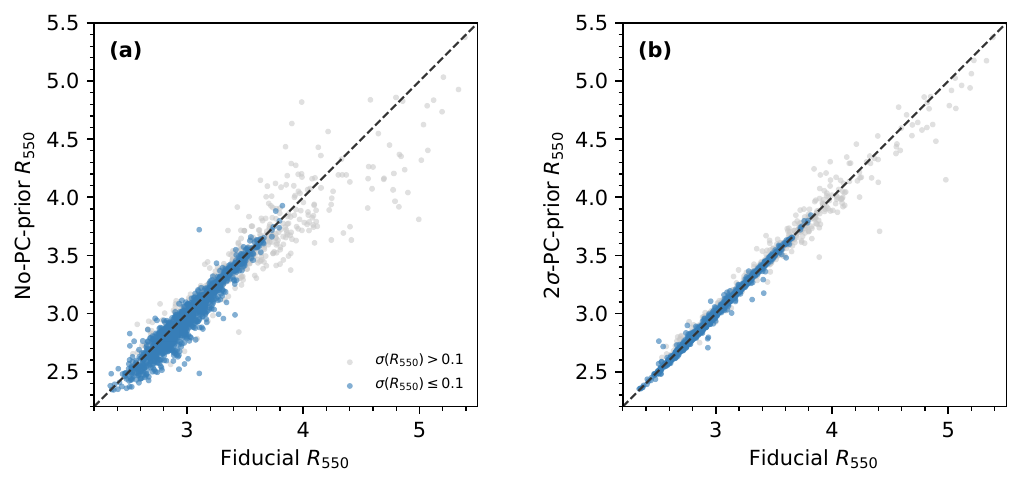}
    \caption{Comparison of \(\rfive\) from the fiducial \(1\sigma\) PC prior analysis
with the results obtained (a) without the PC prior for 2357 sources
common to both analyses and (b) using the \(2\sigma\) PC prior for 2393
sources common to both analyses. Blue points denote sources with fiducial
\(\sigma(\rfive)<0.1\), while gray points denote those with
\(\sigma(\rfive)\geq0.1\).}
    \label{fig:pc-prior-r550-comparison}
\end{figure*}

To assess the sensitivity of the SED inference to the empirical PC
prior, we repeat the fiducial analysis under two alternative
assumptions: one with the PC prior removed entirely and one with the
empirical scatter of each PC relation doubled. In the latter case, the
full empirical covariance matrix is scaled as
\(\Sigma_{\rm PC,\,2\sigma}=4\Sigma_{\rm PC}\). Apart from the
treatment of the PC prior, both analyses use the same input photometry,
forward model, auxiliary priors, uncertainty model, and residual-based
quality-control procedure as the fiducial analysis.
Figure~\ref{fig:pc-prior-uncertainty-ratios} compares the posterior
uncertainties of all six sampled parameters, while
Fig.~\ref{fig:pc-prior-r550-comparison} compares the inferred
\(\rfive\) values for individual sources.

Removing the PC prior has the largest effect on the posterior
uncertainties of \(\teff\) and \(\afive\). Their median uncertainty
ratios relative to the fiducial analysis are
\(2.789^{+1.035}_{-0.676}\) and
\(3.004^{+0.756}_{-0.846}\), respectively. The uncertainty in
\(\log(R/D)\) also increases substantially, with a median ratio of
\(1.825^{+0.409}_{-0.488}\). By comparison, the changes are smaller
for \(\logg\), \(\mh\), and \(\rfive\), with median ratios of
\(1.267^{+0.144}_{-0.124}\),
\(1.056^{+0.038}_{-0.034}\), and
\(1.372^{+0.805}_{-0.379}\), respectively.

The impact is smaller when the PC scatter is doubled rather than the
prior being removed. In the \(2\sigma\) PC prior analysis, the median
uncertainty ratios are
\(1.725^{+0.160}_{-0.185}\),
\(1.083^{+0.034}_{-0.036}\),
\(1.039^{+0.032}_{-0.027}\),
\(1.716^{+0.096}_{-0.166}\),
\(1.095^{+0.158}_{-0.095}\), and
\(1.260^{+0.238}_{-0.152}\) for
\(\teff\), \(\logg\), \(\mh\), \(\afive\), \(\rfive\), and
\(\log(R/D)\), respectively. These results show that weakening the PC
prior primarily degrades the precision of \(\teff\) and \(\afive\),
consistent with its role in constraining the intrinsic colors and
alleviating the \(\teff\)--\(\afive\) degeneracy. The much smaller
changes in \(\logg\) and \(\mh\) reflect the additional constraints
from their auxiliary priors, while the precision of \(\rfive\) is
comparatively insensitive to the strength of the PC prior.

Figure~\ref{fig:pc-prior-r550-comparison} further tests whether
weakening the PC prior changes the inferred \(\rfive\) values
themselves. Panel (a) compares the fiducial and no-PC results for the
2357 sources common to both analyses. The robust scatter in the paired
\(\rfive\) differences is 0.0492 for the full matched sample and
0.0426 for the 1809 sources with fiducial
\(\sigma(\rfive)<0.1\). Although the scatter increases when the PC
prior is removed, the high-precision Cepheids remain closely distributed
around the one-to-one relation.

Panel (b) shows the corresponding comparison for the \(2\sigma\) PC
prior analysis. For the 2393 sources common to the two analyses, the
robust scatter in the paired \(\rfive\) differences is only 0.0137,
decreasing to 0.0112 for the 1838 sources with fiducial
\(\sigma(\rfive)<0.1\). Thus, doubling the PC scatter produces only
minor changes in the inferred \(\rfive\) values.

Together, Figs.~\ref{fig:pc-prior-uncertainty-ratios} and
\ref{fig:pc-prior-r550-comparison} show that the empirical PC prior is
important for obtaining precise \(\teff\) and \(\afive\), but has a
much smaller effect on both the precision and the inferred values of
\(\rfive\).

\section{Sensitivity to fixed \(\logg\) and \(\mh\)}
\label{appendix:fixed-atmosphere}

To assess the sensitivity of the SED inference to the treatment of
\(\logg\) and \(\mh\), we repeat the fiducial analysis with
\(\logg=2.0\) and \(\mh=0.0\) fixed for all sources, while keeping
all other aspects of the analysis unchanged. The inferred \(\teff\),
\(\afive\), and \(\log(R/D)\) remain nearly unchanged relative to the
fiducial results, as do their posterior uncertainties.

\begin{figure}[t]
    \centering
    \includegraphics[width=0.80\columnwidth]{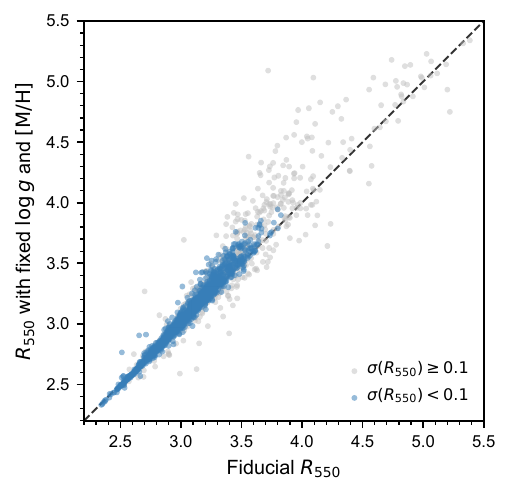}
    \caption{Comparison of \(\rfive\) from the fiducial analysis with the results obtained after fixing \(\logg=2.0\) and \(\mh=0.0\). The comparison includes 2389 sources common to both analyses. Blue points denote sources with fiducial \(\sigma(\rfive)<0.1\), while gray points show the remaining sources.}
    \label{fig:fixed-atmosphere-1to1}
\end{figure}

Figure~\ref{fig:fixed-atmosphere-1to1} further examines the effect on
the inferred \(\rfive\) values. The robust scatter in the paired
\(\rfive\) differences is 0.0377 for the full matched sample and
decreases to 0.0283 for the 1794 sources for which both fits satisfy
\(\sigma(\rfive)<0.1\). These sources remain closely
distributed around the one-to-one relation, indicating that the
inferred \(\rfive\) values are only weakly sensitive to the adopted
treatment of \(\logg\) and \(\mh\).

\section{Sensitivity to the adopted extinction law}
\label{appendix:extinction-law}

\begin{figure*}[t]
  \centering
  \includegraphics[width=0.80\textwidth]{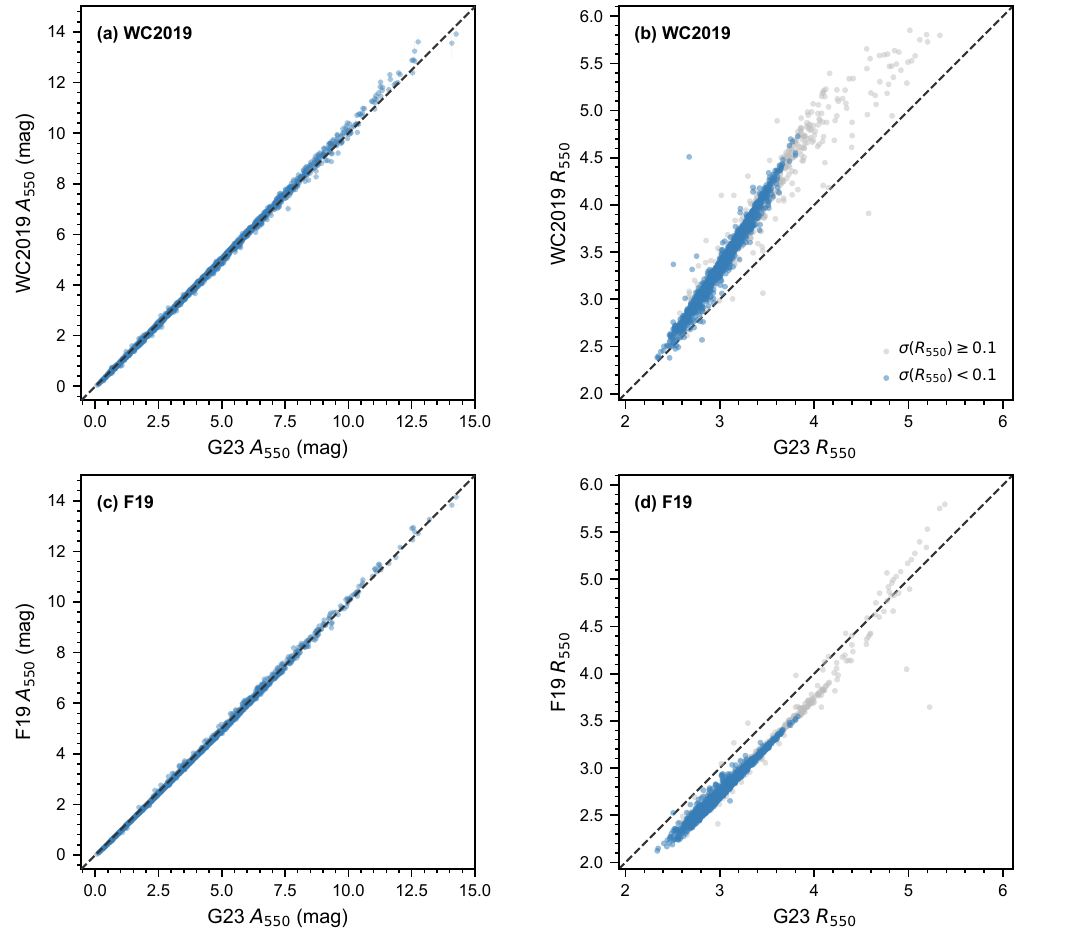}
\caption{Comparison of \(\afive\) and \(\rfive\) from the fiducial G23 analysis
with the results obtained using WC2019 in panels (a) and (b) and F19
in panels (c) and (d).
Panels (a) and (b) contain the 2372 sources common to the G23 and
WC2019 analyses, while panels (c) and (d) contain the 2192 sources
common to the G23 and F19 analyses. In panels (b)
and (d), blue points have fiducial \(\sigma(\rfive)<0.1\), and gray
points have \(\sigma(\rfive)\geq0.1\).}
  \label{fig:extinction-law-sensitivity}
\end{figure*}

To assess the sensitivity of the SED inference to the adopted
extinction law, we repeat the fiducial analysis using the WC2019 and
F19 extinction laws, while keeping all other aspects of the analysis
unchanged. The final G23, WC2019, and F19 samples contain 2410, 2413,
and 2212 sources, respectively. The inferred \(\teff\), \(\logg\),
\(\mh\), \(\afive\), and \(\log(R/D)\) remain nearly unchanged
relative to the fiducial results, as do their posterior uncertainties.

Figure~\ref{fig:extinction-law-sensitivity} compares the extinction
parameters inferred with the three extinction laws. The \(\afive\)
values obtained with both WC2019 and F19 closely follow the one-to-one
relation with the fiducial G23 results. In contrast, the inferred
\(\rfive\) values show systematic differences that depend on the
adopted extinction law.

For WC2019, the difference relative to G23 varies systematically with
\(\rfive\) and cannot be described by a simple constant offset. For
the 1816 high-precision Cepheids with fiducial
\(\sigma(\rfive)<0.1\), an ordinary least-squares fit to the posterior
median values gives
\(
\rfive^{\mathrm{WC2019}}
=(1.558\pm0.007)\rfive^{\mathrm{G23}}-(1.312\pm0.022).
\)
Thus, WC2019 introduces both a scale and a zero-point difference
relative to G23.

For F19, the difference relative to G23 is instead approximately
constant. For the 1632 high-precision Cepheids with fiducial
\(\sigma(\rfive)<0.1\), the median difference is
\(\rfive^{\mathrm{F19}}-\rfive^{\mathrm{G23}}=-0.264\).
F19 therefore yields systematically lower \(\rfive\) values than G23,
primarily through a zero-point shift.

These comparisons show that the relative variations in \(\rfive\)
among sight lines are more robust than its absolute scale, which remains sensitive to the adopted extinction law.

\end{appendix}

\end{document}